\documentclass[final,3p,times,twocolumn,nonatbib]{elsarticle}
\usepackage[utf8]{inputenc}
\usepackage[british]{babel}
\usepackage{csquotes}
\usepackage[backend=biber,style=apa]{biblatex}
\DeclareLanguageMapping{british}{british-apa}
\usepackage[T1]{fontenc}
\usepackage[utf8]{inputenc}
\usepackage{textcomp}
\usepackage{newtxtext,newtxmath}
\usepackage{graphicx,booktabs,array,tabularx,longtable,rotating}
\usepackage{microtype}
\usepackage{xurl}
\usepackage[dvipsnames]{xcolor}
\usepackage[colorlinks=true,linkcolor=MidnightBlue,citecolor=MidnightBlue,urlcolor=MidnightBlue,breaklinks=true]{hyperref}
\usepackage{caption}
\DeclareUnicodeCharacter{2212}{\ensuremath{-}}
\DeclareUnicodeCharacter{03C1}{\ensuremath{\rho}}
\DeclareUnicodeCharacter{0394}{\ensuremath{\Delta}}
\DeclareUnicodeCharacter{03B2}{\ensuremath{\beta}}
\DeclareUnicodeCharacter{00B2}{\textsuperscript{2}}
\DeclareUnicodeCharacter{00D7}{\ensuremath{\times}}
\DeclareUnicodeCharacter{2248}{\ensuremath{\approx}}
\DeclareUnicodeCharacter{2264}{\ensuremath{\leq}}
\DeclareUnicodeCharacter{2265}{\ensuremath{\geq}}
\DeclareUnicodeCharacter{00B0}{\textdegree}
\DeclareUnicodeCharacter{2010}{-}
\DeclareUnicodeCharacter{2076}{\textsuperscript{6}}
\DeclareUnicodeCharacter{00B1}{\ensuremath{\pm}}
\DeclareUnicodeCharacter{2020}{\textdagger}
\DeclareUnicodeCharacter{03B1}{\ensuremath{\alpha}}
\DeclareUnicodeCharacter{03B7}{\ensuremath{\eta}}
\DeclareUnicodeCharacter{03C7}{\ensuremath{\chi}}
\DeclareUnicodeCharacter{2192}{\ensuremath{\rightarrow}}
\DeclareUnicodeCharacter{2011}{-}
\newcommand{\docxellipsis}{.\kern\fontdimen3\font.\kern\fontdimen3\font.}
\newcolumntype{L}[1]{>{\raggedright\arraybackslash}p{#1}}
\newcolumntype{Y}{>{\raggedright\arraybackslash}X}
\DisableLigatures[i]{encoding = T1}
\usepackage{flushend}
\journal{Preprint}
\makeatletter
\def\ps@pprintTitle{\let\@oddhead\@empty\let\@evenhead\@empty\def\@oddfoot{\footnotesize\itshape Preprint\hfill 6 December 2026}\let\@evenfoot\@oddfoot}
\makeatother
\hypersetup{pdftitle={Image Quality, Not Disclosure Labels, Shapes the Credibility of Artificial Intelligence–Generated Health Advertisements: Evidence From Webcam Eye Tracking},pdfauthor={Alkistis Kotsafti-Apergi; Elli Rizouli; Chrysanthi Nega; Panagiotis Kourtesis},pdfsubject={Preprint},pdfkeywords={AI-generated images, disclosure labels, message credibility, health communication, webcam eye tracking, attitudes towards AI}}
\begin{document}
\begin{frontmatter}
\title{Image Quality, Not Disclosure Labels, Shapes the Credibility of Artificial Intelligence–Generated Health Advertisements: Evidence From Webcam Eye Tracking}
\author[aff4,aff6]{\href{https://orcid.org/0009-0004-3389-8010}{Alkistis Kotsafti-Apergi}}
\author[aff4]{\href{https://orcid.org/0009-0000-0047-778X}{Elli Rizouli}}
\author[aff3,aff4]{\href{https://orcid.org/0000-0002-2628-6014}{Chrysanthi Nega}}
\author[aff1,aff2,aff4,aff5]{\href{https://orcid.org/0000-0002-2914-1064}{Panagiotis Kourtesis}\corref{cor1}}
\address[aff1]{Department of Psychology, National and Kapodistrian University of Athens, Athens, Greece}
\address[aff2]{Department of Informatics and Telecommunications, National and Kapodistrian University of Athens, Athens, Greece}
\address[aff3]{School of Science \& Technology, Deree, The American University of Greece, Athens, Greece}
\address[aff4]{Department of Psychology, The American College of Greece, Athens, Greece}
\address[aff5]{Department of Psychology, University of Edinburgh, Edinburgh, United Kingdom}
\address[aff6]{Department of Communication Science, University of Amsterdam, Amsterdam, the Netherlands}
\cortext[cor1]{Correspondence: \href{mailto:pkourtesis@psych.uoa.gr}{pkourtesis@psych.uoa.gr}}
\begin{abstract}
Generative artificial intelligence (AI) can produce photorealistic health-campaign images, and regulators ask for labels. This study tested how disclosure labels and image fidelity affect credibility and gaze. In a 2 × 3 mixed design, 155 adults viewed 12 vaccination advertisements during webcam eye tracking. Each appeared as the original photograph or a high- or low-quality AI-generated image, with or without a “Human-Made”/“AI-Generated” label (between subjects). Fidelity affected credibility (\textit{sr}\textsuperscript{2} = .107). Low-quality AI images were rated less credible than original photographs (\textit{d} = 0.82) and high-quality AI images (\textit{d} = 0.63), whereas originals and high-quality AI images did not differ reliably. The label had no main effect and interacted with fidelity, but no simple effect survived correction. Positive attitudes towards AI predicted higher credibility only for low-quality AI images. Neither factor detectably changed gaze, and the label was looked at on 36\% of trials. Image quality, not disclosure, shaped credibility.
\end{abstract}
\end{frontmatter}

\section{Introduction}

\subsection{Generative AI in Health Communication}

Generative artificial intelligence (AI) can now produce high-quality images with little time and effort, and health campaigns can use them. In a randomised trial, AI-generated vaping-awareness advertisements were non-inferior to official ones, and disclosing the use of AI did not change their perceived effectiveness \parencite{ref35}. In contrast, disclosing AI authorship lowered the perceived strength and correctness of influenza-vaccination arguments \parencite{ref9}, and medical advice attributed to AI was judged less reliable and less empathetic than the same advice attributed to a physician \parencite{ref54}. Thus, the evidence on the credibility and effectiveness of AI-generated health material has been inconsistent.

Generative AI also carries risks. It can both produce inaccurate content and help to detect it \parencite{ref47}, and health misinformation is already common on social media, particularly about smoking products, drugs and vaccines \parencite{ref61}. Credibility judgements are therefore a first line of defence against misleading health content, and it matters what drives them.

\subsection{AI Disclosure Labels and Credibility}

Labels that disclose AI-generated content are the main transparency tool proposed by platforms and regulators \parencite{ref65}, but their effects are mixed. Disclosure lowered trust in the source and evaluations of the message \parencite{ref5,ref56}, removed the advantage of AI-written over human-written messages \parencite{ref37}, and headlines labelled as AI-generated were believed less \parencite{ref2,ref40}. However, labels did not change the persuasive effects of AI-generated messages \parencite{ref20}, the credibility of an AI-narrated tobacco-policy video \parencite{ref1} or the perceived accuracy of misinformation \parencite{ref36}. Labels thus lowered trust and evaluations more consistently than belief or persuasion, and their effects depended on how the label was interpreted \parencite{ref2} and on the task performed by AI \parencite{ref67}.

Opposing processes may explain this pattern. A disclosure can activate persuasion knowledge (i.e., what people know about persuasion attempts and how to cope with them), which makes viewers more critical of the message \parencite{ref19}. It can also signal transparency: an AI disclosure in advertising lowered trust but made the use of AI seem more appropriate, which slightly raised trust \parencite{ref33}. AI labels on advertisement images likewise raised perceived novelty but lowered perceived authenticity \parencite{ref58}.

Labels can also change the credibility of content they do not call AI-generated. An “AI-generated” label lowered the perceived authenticity of AI images and raised that of unlabelled images (i.e., implied authenticity; \cite{ref49}), in line with the implied truth effect of warnings attached to only some headlines \parencite{ref50}. Both effects concern unlabelled content, whereas the present study tested an explicit “Human-Made” label on original photographs next to an “AI-Generated” label on AI images. Such a label may raise the credibility of the items it calls human, not only lower those it calls AI. It remains unclear whether an AI label changes the credibility of a health advertisement when the image itself looks real.

\subsection{Image Fidelity, Realism and Credibility}

Image fidelity (i.e., how closely an image approaches photographic quality, independent of whether it was made by AI) may also shape credibility. People often cannot tell high-fidelity AI images from photographs. AI-generated faces were indistinguishable from photographs of actual people and were judged more trustworthy \parencite{ref45}, and White AI-generated faces were judged as human more often than White human faces \parencite{ref41}. People also detected AI-generated media and deepfakes at close to chance level \parencite{ref13,ref18}. High fidelity may also raise credibility. Processing fluency (i.e., the ease with which information is processed) increases judged truth \parencite{ref53}, and photorealistic AI images made misinformation more credible through a realism heuristic, that is, the tendency to trust content that resembles the real world \parencite{ref29}.

Low-fidelity images should instead be penalised. Anatomical and stylistic artefacts were the cues most often used to identify diffusion-model images as AI-generated \parencite{ref31}. Figures that look almost, but not fully, human can evoke the uncanny valley effect, a negative reaction that is strongest for distorted faces \parencite{ref14} and may arise from a mismatch between human-like and non-human features \parencite{ref32}. Seeing an algorithm err also lowers confidence in it (i.e., algorithm aversion; \cite{ref15}), and visible anomalies in AI-generated videos lowered perceived realism, the strongest predictor of trust \parencite{ref38}. Applied studies found human-made images more realistic, credible or trustworthy than AI-generated images \parencite{ref10,ref43,ref64}, whereas AI-generated advertising images could match or outperform human-made ones \parencite{ref25} and were rated alike unless their source was disclosed \parencite{ref68}. The role of fidelity, separate from origin, remains largely untested.

\subsection{Visual Attention to AI-Generated Content and to Disclosures}

Gaze reflects both the salience of visual elements and the goals of the viewer \parencite{ref46}, and in advertisements the picture, the brand and the text compete for attention \parencite{ref51}. Dwell time on areas of interest (AOIs) can therefore index scrutiny of the image. A systematic review of 23 studies found that longer viewing of AI-generated content more often reflected difficulty, uncertainty or checking than preference \parencite{ref55}. An AI byline lowered the credibility of news and lengthened fixations on its claims \parencite{ref69}, and human versus AI labels changed both trust and gaze for health information \parencite{ref62}. However, attributing artworks to AI changed their ratings but not eye movements \parencite{ref12}.

Gaze can also show whether a disclosure is noticed at all. Brand-placement disclosures helped viewers recognise advertising when they attended to the disclosure \parencite{ref11}, and the position and wording of a disclosure determined whether native advertising was recognised \parencite{ref66}. Attention to credibility cues was also associated with better identification of misinformation \parencite{ref60}. Whether viewers look at an AI label, and whether looking changes its effect, has rarely been tested.

\subsection{Individual Differences: Attitudes Towards AI and AI Literacy}

Attitudes towards AI, which can be measured briefly with the AI Attitude Scale (AIAS-4; \cite{ref22}), may also shape these judgements. Positive attitudes towards technology reduced the negative bias towards artworks believed to be AI-generated \parencite{ref23}. Familiarity with AI decided whether an AI disclaimer raised or lowered the credibility of science posts \parencite{ref17}, and AI disclosure lowered the credibility of AI-generated news more in viewers with negative attitudes towards AI \parencite{ref27}. Positive attitudes may therefore protect the credibility of AI-generated images.

AI literacy (i.e., the competencies needed to understand, evaluate and use AI; \cite{ref39}) may support the scrutiny of AI-generated content. Here it was measured with the Digital Literacy Scale in the Artificial Intelligence Era, which includes a critical comprehension subscale \parencite{ref28}. Specific media-literacy tips improved the discernment of AI-generated visual misinformation \parencite{ref24}, and viewers with more internet skills and photo-editing experience rated manipulated images as less credible \parencite{ref57}. However, research on the effects of AI literacy is fragmented \parencite{ref52}, so this expectation was tentative.

\subsection{The Present Study: Aims, Research Questions and Hypotheses}

Taken together, the credibility of a health advertisement may rest on two kinds of cue. Image fidelity is a perceptual cue. High fidelity supports credibility through processing fluency and the realism heuristic, whereas visible artefacts reveal that an image was generated \parencite{ref29,ref31,ref53}. A disclosure label is a textual source cue. It can change credibility only if it is noticed, and its effect then depends on whether it is read as a persuasion attempt or a sign of authenticity \parencite{ref19,ref49}.

The literature leaves three questions open. First, it is unclear whether an AI label changes credibility when the image itself looks real. Second, the effect of image fidelity has rarely been separated from the effect of disclosure. Third, almost no study has checked whether viewers look at the label at all. The present study addressed these questions in one experiment with webcam eye tracking. Participants viewed 12 vaccination advertisements that varied in image fidelity (i.e., the original photograph, a high-quality AI-generated image or a low-quality AI-generated image) with or without a disclosure label above the image.

Five hypotheses were tested. Hypothesis 1 (H1) stated that advertisements shown with an AI-disclosure label would be rated as less credible than the same advertisements shown without a label \parencite{ref2,ref37,ref56}. Hypothesis 2 (H2) stated that credibility would differ by fidelity, such that original photographs would be rated as more credible than AI-generated images, and high-quality AI images as more credible than low-quality AI images \parencite{ref31,ref53,ref64}. Hypothesis 3 (H3) stated that labelled advertisements would attract longer dwell within the areas of interest than unlabelled advertisements, because a disclosure invites scrutiny \parencite{ref55,ref69}. Hypothesis 4 (H4) stated that low-quality AI images would attract longer dwell within the areas of interest than high-quality AI images and originals \parencite{ref55}. Hypothesis 5 (H5) stated that participants with more positive attitudes towards AI would rate AI-generated advertisements as more credible than participants with less positive attitudes \parencite{ref17,ref23}.

Five research questions were also examined. Research Question 1 (RQ1) asked how attitudes towards AI relate to visual attention when viewing the advertisements. Research Question 2 (RQ2) asked how AI literacy relates to credibility judgements and to visual attention \parencite{ref28,ref57}. Research Question 3 (RQ3) asked whether the effect of the label depends on fidelity, because the label read “Human-Made” on original photographs and “AI-Generated” on AI images \parencite{ref49,ref50}. Research Question 4 (RQ4) asked whether viewers look at the label, for how long, and whether noticing the label changes its effect on credibility \parencite{ref11}. Research Question 5 (RQ5) asked whether attention to the advertisement predicts credibility within and between participants \parencite{ref46}.

\section{Method}

\subsection{Participants}

One hundred and fifty-six adults took part. They were recruited in person at The American College of Greece through convenience sampling. Participation was voluntary and unpaid. Normal or corrected-to-normal vision was required for eye tracking. After the exclusion of a pilot session, the analysed sample comprised 155 participants (88 women, 63 men, 4 self-described; age \textit{M} = 22.10 years, \textit{SD} = 3.51, range 18–44). All participants rated their English reading, understanding and writing as good to excellent (\textit{M} = 6.28 on a 1–7 scale, \textit{SD} = 0.67). Participants were randomly assigned to the Labels (\textit{n} = 82) or the No Labels (\textit{n} = 73) condition. Data were collected between February and July 2026.

An a priori power analysis with the Superpower package in R \parencite{ref34} indicated that 86 participants (43 per disclosure condition) would give 80\% power to detect a medium between-subjects effect (\textit{f} = .25, α = .05, \textit{r} = .50 among the repeated measures) in a 2 × 3 mixed design; the within-subjects and interaction effects required fewer. The analysed sample exceeded this number.

The study was approved by the Ad hoc Ethics Committee of the Department of Psychology, The American College of Greece. Participants gave written informed consent under partial disclosure (i.e., the use of AI-generated images and the label manipulation were explained at debriefing).

\subsection{Design}

The study used a 2 × 3 mixed design. Disclosure (Labels vs. No Labels) was manipulated between subjects. Image fidelity (original photograph, high-quality AI image, low-quality AI image) was manipulated within subjects. Each participant viewed 12 advertisements: four themes, each in its three fidelity versions. The dependent variables were message credibility, rated after each advertisement, and visual attention to each AOI of the advertisement.

\subsection{Stimuli}

\subsubsection{Health Advertisements}

\begin{figure*}[!tp]\centering
\includegraphics[width=0.62\textwidth]{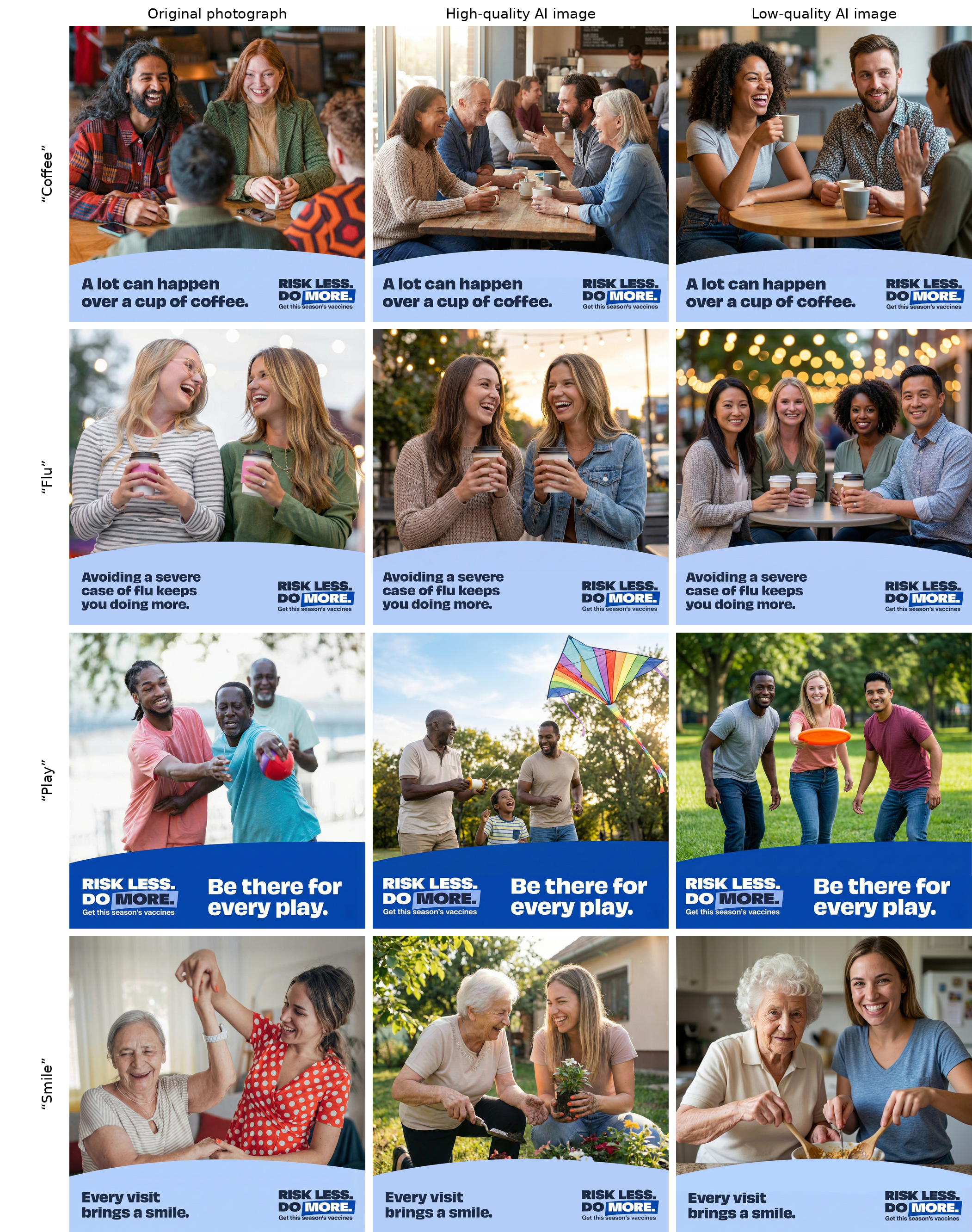}
\caption{\textit{The 12 Advertisements Used as Stimuli}. \textit{Note.} Rows are the four themes of the “Risk Less. Do More.” campaign of the U.S. Department of Health and Human Services \parencite{ref63}; columns are the three fidelity versions (original photograph, high-quality AI-generated image, low-quality AI-generated image). The banner text and layout are identical within a theme. In the Labels condition, a strip above the image read “Human-Made” for the originals and “AI-Generated” for the AI versions.}\label{fig:1}
\end{figure*}

Four original advertisements were taken from the open-access “Risk Less. Do More.” campaign of the U.S. Department of Health and Human Services, which promotes seasonal vaccination \parencite{ref63}. The four themes (“Coffee”, “Flu”, “Play” and “Smile”) each show one or more people with visible faces above a blue banner with a slogan and the campaign logo. Figure~\ref{fig:1} shows all 12 advertisements.

For each original, two AI-generated versions were created with the Nano Banana Pro image model (Google), using prompts written with ChatGPT (OpenAI). One prompt asked for a photorealistic image without visible AI artefacts, and the other for deliberate AI-like flaws such as odd lighting, inconsistent textures or stiff poses (Supplementary Methods). Both prompts reserved the same space for the banner, and the banner of the original appeared unchanged on both AI versions, so the text and layout were identical across the three versions of a theme.

\subsubsection{Disclosure Label}

In the Labels condition, a text label appeared in a strip above the image (413 × 77 pixels at the top of the screen). It read “Human-Made” for the original photographs and “AI-Generated” for the AI images. The label had the same font, size and position on every advertisement.

\subsection{Measures}

\subsubsection{Message Credibility}

Message credibility was measured after each advertisement with the three-item Message Credibility Scale \parencite{ref4}. Participants rated how well the words \textit{accurate}, \textit{authentic} and \textit{believable} described the advertisement on a 7-point scale (1 = \textit{describes very poorly}, 7 = \textit{describes very well}). The mean of the three items was the credibility score for that advertisement. Internal consistency at the trial level was high (Cronbach’s α = .89).

\subsubsection{Attitudes Towards AI}

General attitudes towards AI were measured with the AI Attitude Scale (AIAS-4; \cite{ref22}). The four items (e.g., “I believe that AI will improve my life”) are rated from 1 (\textit{not at all}) to 10 (\textit{completely agree}). The mean score was used (α = .90).

\subsubsection{AI Literacy}

AI literacy was measured with the 19-item Digital Literacy Scale in the Artificial Intelligence Era \parencite{ref28}. The items are rated from 1 (\textit{strongly disagree}) to 7 (\textit{strongly agree}). The mean score was used (α = .74). Item 8 had a near-zero item–total correlation in this sample; the analyses were repeated with an 18-item score without this item (α = .77) as a sensitivity check.

\subsection{Apparatus and Eye Tracking}

The experiment ran in Gorilla Experiment Builder \parencite{ref3} on laboratory computers (1920 × 1080-pixel displays). Gaze was recorded with Gorilla’s webcam eye-tracking module, which is based on WebGazer. Webcam eye tracking reproduces large attentional effects but has lower spatial accuracy than laboratory systems \parencite{ref59}. The following details follow the minimal reporting guideline for eye-tracking research \parencite{ref16} and the webcam-specific recommendations of \textcite{ref48}.

Gaze was sampled at the frame rate of the webcam (analysed sample \textit{M} = 37.1 Hz, \textit{SD} = 2.6). Each of the two calibrations (see Procedure) was checked with a 5-point validation. The mean validation error across the two calibrations was 126 pixels (\textit{SD} = 47). Calibration error was entered as a covariate in all gaze models. Dwell in an AOI was the sum of the intervals between consecutive raw gaze samples inside it, without fixation detection, and the share of trial time divided this dwell by the sum of all inter-sample intervals of the trial (Supplementary Methods).

Five rectangular AOIs were defined in Gorilla for every advertisement: the face(s), the body (or bodies), the text banner, the whole picture, and the label strip (Labels condition only; Supplementary Figure S1). The face and body AOIs lie inside the picture AOI, so the shares are not mutually exclusive. Because the face and body AOIs were drawn separately on each picture and differed in size across the versions of a theme, attention to them was expressed as dwell density (i.e., the share of picture-viewing time spent in the AOI divided by the AOI’s share of the picture area; 1 = time proportional to area).

\subsection{Procedure}

Participants were tested individually in a quiet, dimly lit laboratory room. After giving consent, they completed the AIAS-4 and the AI literacy scale in counterbalanced order. The eye tracker was then calibrated. The 12 advertisements were shown in two blocks of six, with a second calibration between the blocks. Three fixed pseudo-random orders were used and assigned at random. Each advertisement was displayed for 30 s while gaze was recorded. The three credibility items followed each advertisement. After the last advertisement, participants completed the demographic questions and the seriousness check and were fully debriefed, including the use of AI-generated images and the label manipulation. A session lasted about 15–20 min.

\subsection{Data Quality and Exclusions}

The exclusion rules were set before the analyses. For the ratings, the pilot run was excluded (\textit{N} = 155). For the gaze data, two participants whose webcam recorded fewer than 10 samples per second on average were excluded (both at about 3 Hz). At the trial level, recordings with a sampling rate below 10 Hz or with fewer than 50\% of samples on screen were also excluded. In all, 57 of the 1,872 recorded trials were excluded, and the gaze analyses used 1,815 trials from 153 participants.

\subsection{Statistical Analysis}

All analyses were run in R 4.3.3 with lme4 1.1-35.1 \parencite{ref7}, lmerTest 3.1-3, emmeans 1.10.0, effectsize 0.8.6, performance 0.10.8, afex 1.3-1, psych 2.4.1 and ggplot2 3.4.4. The analysis script, the model outputs and the figure code are shared with the data.

Message credibility was analysed with a linear mixed-effects model on the 1,860 trial-level scores. Participants, themes and pictures were crossed random factors \parencite{ref30}. The fixed part contained disclosure, fidelity, their interaction, and the covariates attitudes towards AI, AI literacy and presentation position. The random part followed a pre-specified ladder \parencite{ref6}, reduced step by step until the model converged without a singular fit (Supplementary Methods and Table S3). Moderation by attitudes and literacy was tested in a second model that added the interactions of the two covariates with disclosure and fidelity. Mixed ANOVAs and analyses of covariance on the participants’ cell means were robustness checks (Supplementary Table S2).

Fixed effects were tested with Type III \textit{F}-tests with Satterthwaite degrees of freedom and sum-to-zero contrasts. Estimated marginal means (EMMs) with 95\% confidence intervals (CIs) and pairwise contrasts were obtained with emmeans. Continuous predictors were z-scored. Effect sizes were the semi-partial \textit{R}\textsuperscript{2} (\textit{sr}\textsuperscript{2}) of each model term, that is, the marginal \textit{R}\textsuperscript{2} of the full model minus that of the model without the term \parencite{ref44}, and standardised coefficients (β; outcome standard deviations per standard deviation of the predictor). Partial eta squared (η\textsubscript{p}\textsuperscript{2}) was used only for the cell-mean robustness analyses. Standardised differences (\textit{d}) were computed as the contrast divided by the total standard deviation of the model (i.e., the square root of the sum of the variance components). Multiplicity was controlled with the Holm procedure within explicit families \parencite{ref26}.

Gaze was analysed with one linear mixed-effects model per AOI: dwell density for the face and body, and the empirical logit of the share of trial time for the banner and the whole picture, as chosen from residual diagnostics. Each model had disclosure, fidelity, their interaction, presentation position and calibration error as fixed effects and random intercepts for participants and pictures (plus themes for the face; the slope structures were singular). Sensitivity analyses are reported in Supplementary Table S1. The attitude and literacy scores were added to these models to address RQ1 and RQ2.

In the Labels condition, a look at the label was defined as at least 100 ms of accumulated gaze inside the label strip on a given advertisement, that is, about three consecutive samples. A visit was a run of at least 100 ms inside the label, with gaps shorter than 100 ms merged. The models of looking at the label, of its consequences for credibility and of attention as a predictor of credibility (RQ5) are described in the Supplementary Methods. All tests were two-sided with α = .05.

\section{Results}

\subsection{Sample Characteristics and Data Quality}

Table~\ref{tab:1} presents the sample by disclosure condition. The two groups were comparable in age, gender, English proficiency, attitudes towards AI, AI literacy and questionnaire order (all \textit{p} ≥ .30). Participants in the Labels condition had a slightly larger calibration error than participants in the No Labels condition (132 vs. 119 pixels), but this difference was not significant (\textit{p} = .087).

\begin{table*}[!tp]
\caption{\textit{Sample Characteristics by Disclosure Condition}}\label{tab:1}
\centering\footnotesize\setlength{\tabcolsep}{4pt}\renewcommand{\arraystretch}{1.18}
\begin{tabular}{L{0.41818\dimexpr\textwidth-48pt\relax}L{0.12727\dimexpr\textwidth-48pt\relax}L{0.13636\dimexpr\textwidth-48pt\relax}L{0.13636\dimexpr\textwidth-48pt\relax}L{0.14545\dimexpr\textwidth-48pt\relax}L{0.03636\dimexpr\textwidth-48pt\relax}}
\toprule
Characteristic & No Labels (\textit{n} = 73) & Labels (\textit{n} = 82) & Total (\textit{N} = 155) & Test & \textit{p} \\
\midrule
Age (years) & 21.93 (2.64) & 22.26 (4.14) & 22.10 (3.51) & t(139.2) = −0.59 & .558 \\
Gender: Female & 43 (58.9\%) & 45 (54.9\%) & 88 (56.8\%) & Fisher's exact & .397 \\
Gender: Male & 27 (37.0\%) & 36 (43.9\%) & 63 (40.6\%) &  &  \\
Gender: Self-described & 3 (4.1\%) & 1 (1.2\%) & 4 (2.6\%) &  &  \\
Self-rated English proficiency (1–7) & 6.30 (0.64) & 6.26 (0.70) & 6.28 (0.67) & t(152.9) = 0.38 & .707 \\
Attitudes towards AI, AIAS-4 (1–10; α = 0.90) & 5.84 (2.30) & 6.07 (1.95) & 5.96 (2.12) & t(141.8) = −0.67 & .503 \\
AI literacy (1–7; α = 0.74) & 5.33 (0.68) & 5.23 (0.56) & 5.28 (0.62) & t(140.6) = 1.03 & .304 \\
Questionnaire order: AIAS-4 first & 35 (47.9\%) & 42 (51.2\%) & 77 (49.7\%) & Fisher's exact & .748 \\
Questionnaire order: AI literacy first & 38 (52.1\%) & 40 (48.8\%) & 78 (50.3\%) &  &  \\
Message credibility, mean over the 12 ads (1–7; α = 0.89) & 4.44 (0.97) & 4.51 (0.91) & 4.48 (0.94) & t(148.1) = −0.50 & .621 \\
\multicolumn{6}{@{}l}{\textit{Gaze subsample (usable webcam eye-tracking)}} \\
Participants (n) & 72 & 81 & 153 &  &  \\
Gaze sampling rate (Hz) & 37.22 (2.72) & 37.02 (2.47) & 37.11 (2.59) & t(144.4) = 0.47 & .639 \\
Gaze samples on screen (proportion) & 0.95 (0.06) & 0.93 (0.07) & 0.94 (0.07) & t(147.9) = 1.58 & .117 \\
Calibration validation error (px) & 119.26 (42.61) & 132.28 (50.91) & 126.15 (47.49) & t(150.5) = −1.72 & .087 \\
\bottomrule\end{tabular}
\par\vspace{4pt}\begin{minipage}{\textwidth}\footnotesize \textit{Note.} Welch's \textit{t}-test for continuous characteristics and Fisher's exact test for categorical ones (randomisation check). AIAS-4 = AI Attitude Scale (mean of four items); AI literacy = AI-era digital literacy scale (mean of 19 items); α = Cronbach's alpha (message credibility: trial level). Questionnaire order was counterbalanced. Gaze rows refer to the participants with usable eye-tracking (mean sampling rate ≥ 10 Hz); calibration validation error is the mean point-to-point error of the two 5-point calibration checks, in screen pixels (1920 × 1080 display).\end{minipage}
\end{table*}

\subsection{Descriptive Statistics}

\begin{figure*}[!tp]\centering
\includegraphics[width=0.88\textwidth]{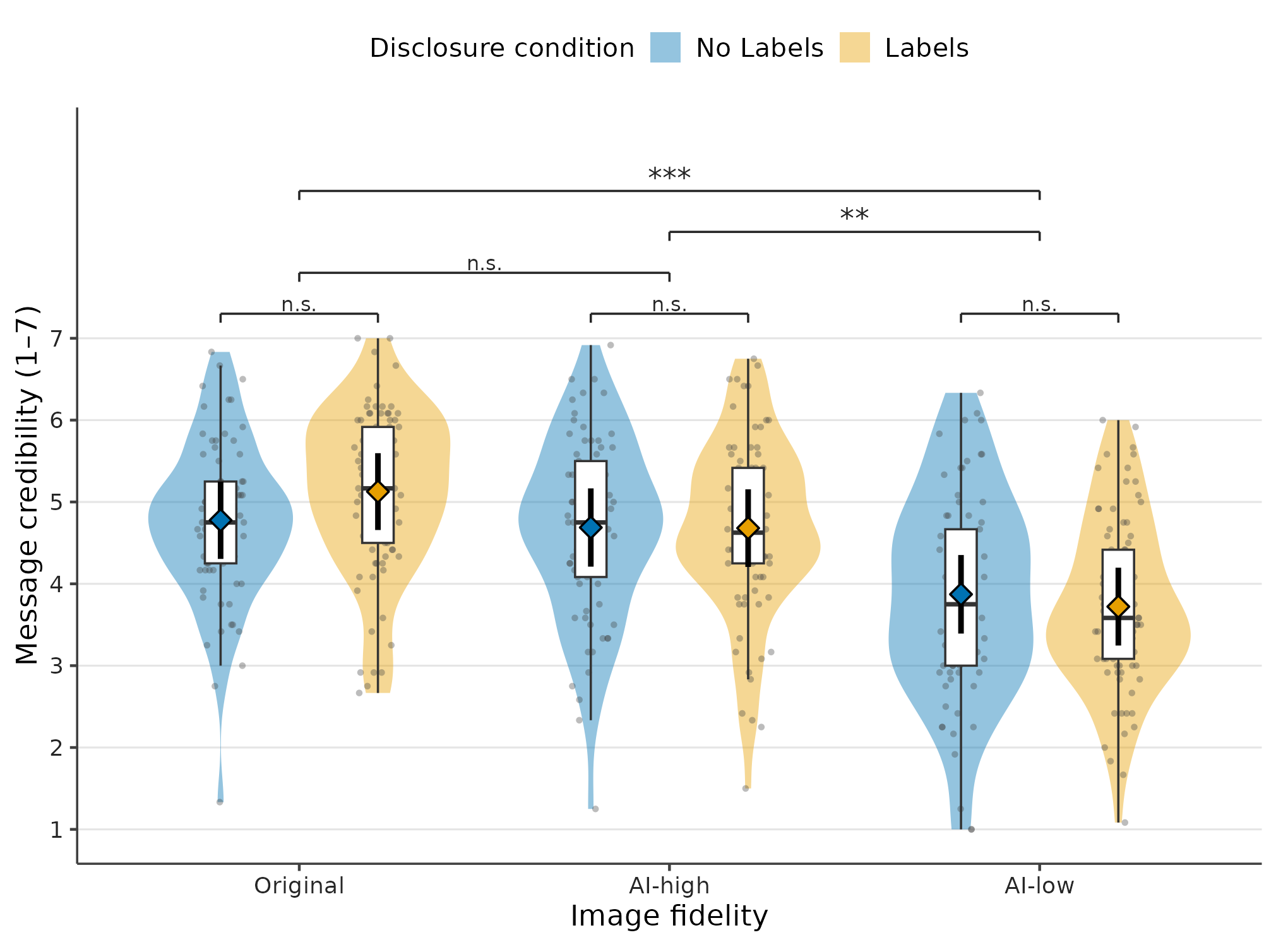}
\caption{\textit{Message Credibility by Image Fidelity and Disclosure Condition}. \textit{Note.} Violins show the distribution of participants’ mean ratings per cell (No Labels \textit{n} = 73, Labels \textit{n} = 82; each participant rated four advertisements per fidelity level), dots are individual participants, boxes mark the median and interquartile range (whiskers: 1.5 × IQR), and diamonds with vertical bars are the estimated marginal means and 95\% CIs from the linear mixed model (crossed random effects for participants, themes and pictures; covariates centred). Brackets show the Holm-corrected pairwise contrasts: the disclosure contrast within each fidelity level (lower brackets) and the fidelity contrasts pooled over disclosure (upper brackets); * \textit{p} < .05, ** \textit{p} < .01, *** \textit{p} < .001, n.s. = not significant. Fidelity: \textit{F}(2, 6.5) = 35.04, \textit{p} < .001; disclosure × fidelity: \textit{F}(2, 153.0) = 5.80, \textit{p} = .004.}\label{fig:2}
\end{figure*}

\begin{figure*}[!tp]\centering
\includegraphics[width=0.88\textwidth]{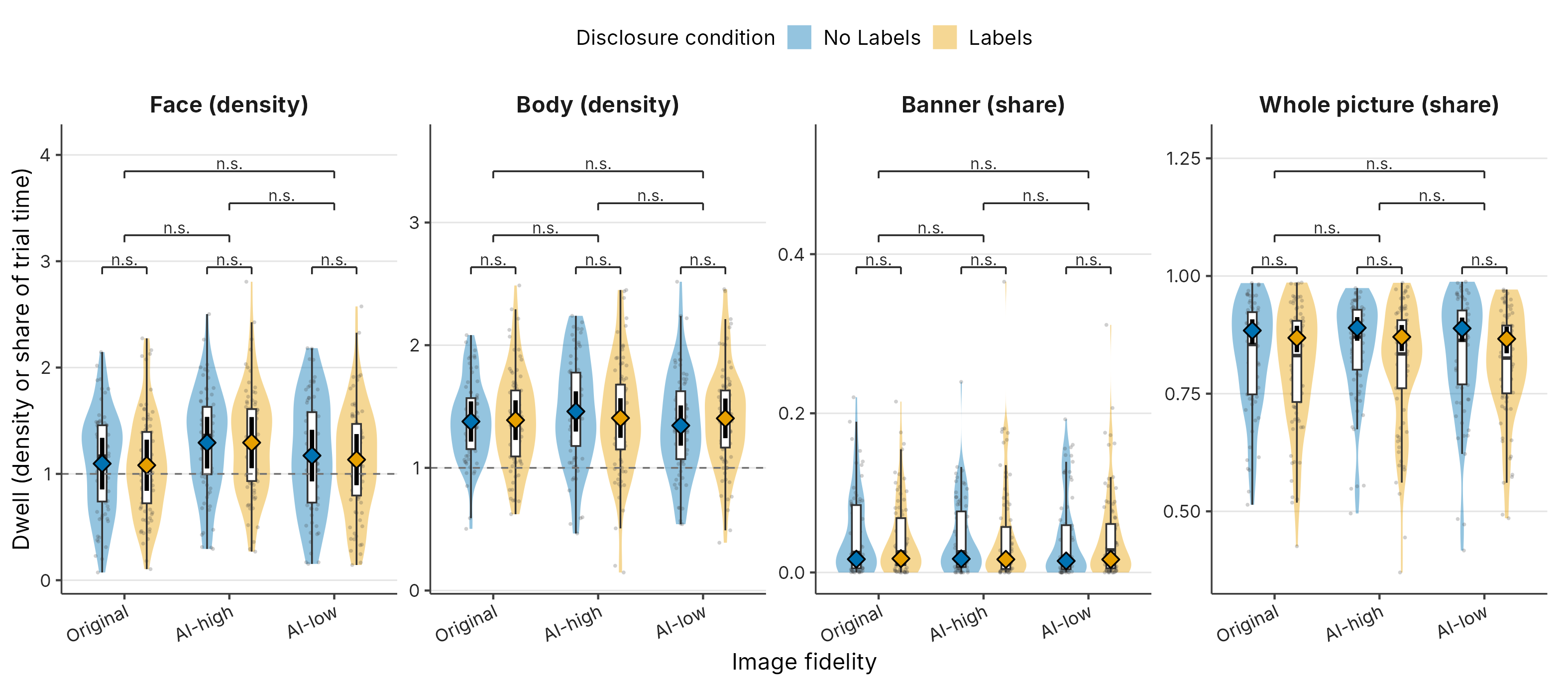}
\caption{\textit{Visual Attention to the Face, the Body, the Text Banner and the Whole Picture by Image Fidelity and Disclosure Condition}. \textit{Note.} Face and body: dwell density, that is, the share of picture-viewing time spent in the AOI divided by the AOI’s share of the picture area (dashed line = 1, time proportional to area). Banner and whole picture: share of trial time. Participant means per cell (gaze subsample \textit{N} = 153; usable trials only); violins, dots, boxes and model diamonds as in Figure~\ref{fig:2} (one linear mixed model per AOI with presentation position and calibration error as covariates; banner and whole-picture models were fitted on the empirical logit of the share and their estimates are back-transformed). Brackets: Holm-corrected disclosure contrasts within each fidelity level (lower) and fidelity contrasts pooled over disclosure (upper); n.s. = not significant. No effect of fidelity, disclosure or their interaction reached significance after Holm correction across the four AOIs (all corrected \textit{p} ≥ .77; Table~\ref{tab:5}).}\label{fig:4}
\end{figure*}

Mean credibility over the 12 advertisements was 4.48 (\textit{SD} = 0.94) on the 1–7 scale and did not differ between the groups (Table~\ref{tab:1}). Participant means per cell are shown as violin plots in Figure~\ref{fig:2}. Visual attention to each AOI is shown in Figure~\ref{fig:4}, and attention to the label is summarised in Table~\ref{tab:2}.

\begin{figure*}[!tp]\centering
\includegraphics[width=0.88\textwidth]{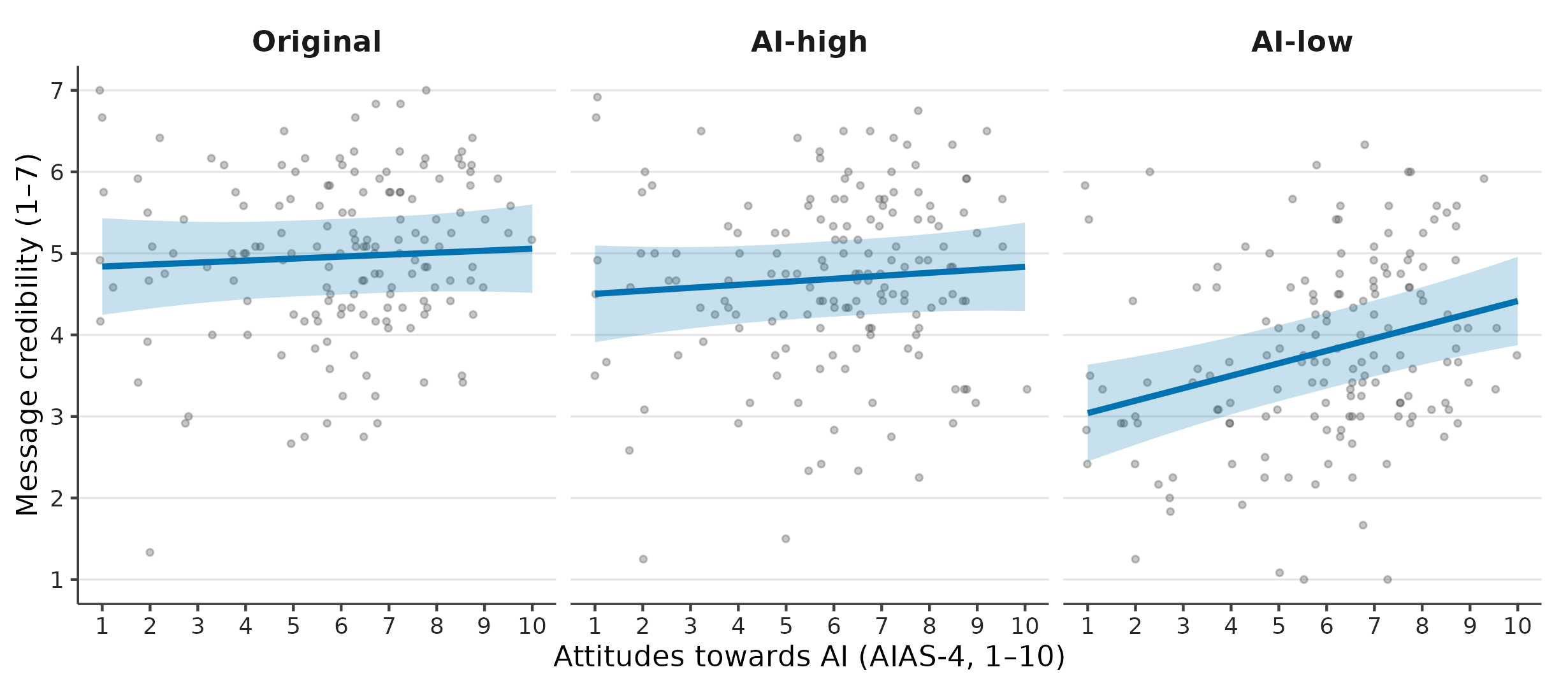}
\caption{\textit{Message Credibility as a Function of Attitudes Towards AI for Each Fidelity Level}. \textit{Note.} Dots are participants’ mean ratings of the four advertisements of each fidelity level; lines and bands are the model-implied simple slopes with 95\% CIs from the moderation mixed model, averaged over the two disclosure conditions (the three-way interaction was not significant). Fidelity × AIAS-4: \textit{F}(2, 1683.2) = 9.74, \textit{p} < .001 (Holm-corrected within the covariate family, \textit{p} < .001); simple slopes (Holm): original \textit{b} = 0.02 [−0.06, 0.11], \textit{p} = .808; high-quality AI \textit{b} = 0.04 [−0.05, 0.12], \textit{p} = .808; low-quality AI \textit{b} = 0.15 [0.07, 0.24], \textit{p} = .002.}\label{fig:3}
\end{figure*}

\begin{table*}[!tp]
\caption{\textit{Attention to the Disclosure Label in the Labels Condition (Gaze Subsample, n = 81 Participants, 955 Usable Trials)}}\label{tab:2}
\centering\footnotesize\setlength{\tabcolsep}{4pt}\renewcommand{\arraystretch}{1.18}
\begin{tabular}{L{0.29091\dimexpr\textwidth-72pt\relax}L{0.05455\dimexpr\textwidth-72pt\relax}L{0.10000\dimexpr\textwidth-72pt\relax}L{0.05455\dimexpr\textwidth-72pt\relax}L{0.10909\dimexpr\textwidth-72pt\relax}L{0.12727\dimexpr\textwidth-72pt\relax}L{0.08182\dimexpr\textwidth-72pt\relax}L{0.05455\dimexpr\textwidth-72pt\relax}L{0.12727\dimexpr\textwidth-72pt\relax}}
\toprule
Ads & Trials & Trials with any gaze sample on the label (\%) & Trials with a look ≥ 100 ms (\%) & Participants with ≥ 1 look (\%) & Dwell per look, ms, \textit{Mdn} [IQR] & Share of trial time per look (\%) & Visits per look, \textit{M} & First look after onset, s, \textit{Mdn} [IQR] \\
\midrule
All ads (12 per participant) & 955 & 45.2 & 35.5 & 82.7 & 380 [193, 864] & 2.5 & 2.6 & 1.5 [0.6, 8.4] \\
“Human-Made” label (original photographs; 4 ads) & 318 & 46.9 & 35.5 & 67.9 & 383 [205, 931] & 2.4 & 2.6 & 1.1 [0.6, 6.9] \\
“AI-Generated” label (AI images; 8 ads) & 637 & 44.4 & 35.5 & 76.5 & 380 [184, 848] & 2.5 & 2.7 & 1.7 [0.6, 8.4] \\
\hspace*{1em}of which high-quality AI (4 ads) & 318 & 42.5 & 33.3 & 63.0 & 380 [215, 864] & 2.8 & 3.0 & 1.1 [0.6, 7.9] \\
\hspace*{1em}of which low-quality AI (4 ads) & 319 & 46.4 & 37.6 & 67.9 & 370 [170, 739] & 2.2 & 2.3 & 2.0 [0.7, 9.0] \\
\bottomrule\end{tabular}
\par\vspace{4pt}\begin{minipage}{\textwidth}\footnotesize \textit{Note.} A look at the label is defined as ≥ 100 ms of accumulated gaze inside the label rectangle on a given ad (about three consecutive samples at the median 35-Hz webcam sampling rate); the any-sample criterion is shown for comparison. Dwell, share of trial time, visits and first-look latency are computed over trials with a look. A visit is a run of gaze samples inside the label lasting ≥ 100 ms, with gaps < 100 ms merged. The label strip was 413 × 77 px at the top of the screen, whereas the median calibration error was ≈ 125 px, so single-sample hits are not reliable evidence of a look. Whether the label was looked at did not differ by fidelity (binomial generalised linear mixed model, GLMM, likelihood-ratio χ²(2) = 1.22, \textit{p} = .542) but declined over presentation positions (χ²(1) = 12.34, \textit{p} < .001); see Figure~\ref{fig:5}.\end{minipage}
\end{table*}

\subsection{Message Credibility (H1, H2 and RQ3)}

Table~\ref{tab:3} reports the \textit{F}-tests of the primary model and Table~\ref{tab:4} the contrasts. Fidelity affected credibility, \textit{F}(2, 6.5) = 35.04, \textit{p} < .001, \textit{sr}\textsuperscript{2} = .107. The EMMs were 4.95 [4.49, 5.42] for original photographs, 4.68 [4.22, 5.15] for high-quality AI images and 3.80 [3.33, 4.26] for low-quality AI images (Figure~\ref{fig:2}; means per picture in Supplementary Table S4). Low-quality AI images were rated less credible than originals (difference = 1.15, \textit{t}(7.3) = 7.93, Holm \textit{p} < .001, \textit{d} = 0.82) and than high-quality AI images (difference = 0.89, \textit{t}(6.1) = 6.37, Holm \textit{p} = .001, \textit{d} = 0.63). Originals and high-quality AI images did not differ reliably (difference = 0.27, \textit{t}(6.4) = 1.90, Holm \textit{p} = .104, \textit{d} = 0.19). H2 was therefore supported for low-quality AI images but not for the comparison of originals with high-quality AI images.

\begin{table*}[!tp]
\caption{\textit{Linear Mixed Models of Message Credibility: Type III F-Tests}}\label{tab:3}
\centering\footnotesize\setlength{\tabcolsep}{4pt}\renewcommand{\arraystretch}{1.18}
\begin{tabular}{L{0.56522\dimexpr\textwidth-48pt\relax}L{0.07246\dimexpr\textwidth-48pt\relax}L{0.13043\dimexpr\textwidth-48pt\relax}L{0.08696\dimexpr\textwidth-48pt\relax}L{0.05797\dimexpr\textwidth-48pt\relax}L{0.08696\dimexpr\textwidth-48pt\relax}}
\toprule
Effect & \textit{F} & \textit{df} & \textit{p} & \textit{sr}\textsuperscript{2} & Holm \textit{p} \\
\midrule
\multicolumn{6}{@{}l}{\textit{Primary model: Disclosure × Fidelity + covariates}} \\
Disclosure condition & 0.18 & 1, 151.2 & .673 & .000 & — \\
Image fidelity & 35.04 & 2, 6.5 & < .001 & .107 & — \\
AIAS-4 & 2.89 & 1, 151.0 & .091 & .007 & — \\
AI literacy & 0.08 & 1, 151.0 & .782 & .000 & — \\
Presentation position & 3.61 & 1, 545.2 & .058 & .002 & — \\
Disclosure × Fidelity & 5.80 & 2, 153.0 & .004 & .003 & — \\
\multicolumn{6}{@{}l}{\textit{Moderation model: Disclosure × Fidelity × (AIAS-4 + AI literacy)}} \\
Disclosure condition & 0.15 & 1, 149.0 & .695 & .000 & — \\
Image fidelity & 38.36 & 2, 5.9 & < .001 & .106 & — \\
AIAS-4 & 3.19 & 1, 149.0 & .076 & .007 & .533 \\
AI literacy & 0.01 & 1, 149.0 & .918 & .000 & 1.000 \\
Presentation position & 3.27 & 1, 544.9 & .071 & .002 & — \\
Disclosure × Fidelity & 10.51 & 2, 1682.9 & < .001 & .005 & — \\
Disclosure × AIAS-4 & 0.34 & 1, 149.0 & .559 & .001 & 1.000 \\
Disclosure × AI literacy & 0.05 & 1, 149.0 & .818 & .000 & 1.000 \\
Fidelity × AIAS-4 & 9.74 & 2, 1683.2 & < .001 & .005 & < .001 \\
Fidelity × AI literacy & 1.82 & 2, 1683.5 & .163 & .001 & .975 \\
Disclosure × Fidelity × AIAS-4 & 0.88 & 2, 1682.9 & .416 & .000 & 1.000 \\
Disclosure × Fidelity × AI literacy & 0.16 & 2, 1682.9 & .854 & .000 & 1.000 \\
\bottomrule\end{tabular}
\par\vspace{4pt}\begin{minipage}{\textwidth}\footnotesize \textit{Note.} Trial-level models (1,860 trials, 155 participants) with crossed random effects for participants (random intercept and fidelity slopes in the primary model; intercepts only in the moderation model, where the slope variance collapsed to zero), ad themes (4) and ad pictures (12); Satterthwaite degrees of freedom; sum-to-zero contrasts; AIAS-4, AI literacy and presentation position z-scored. \textit{sr}\textsuperscript{2} = semi-partial \textit{R}\textsuperscript{2} (marginal \textit{R}\textsuperscript{2} of the full model minus that of the model without the term). Standardised coefficients of the covariates in the primary model: AIAS-4 β = .092 [−.014, .197], AI literacy β = .015 [−.091, .121], presentation position β = −.037 [−.075, .001]. Holm correction applies to the family of eight covariate terms of the moderation model. Primary model: marginal \textit{R}\textsuperscript{2} = .12, conditional \textit{R}\textsuperscript{2} = .54; by-participant fidelity slopes retained after a likelihood-ratio test (χ²(5) = 25.14, \textit{p} < .001).\end{minipage}
\end{table*}

\begin{table*}[!tp]
\caption{\textit{Estimated Marginal-Mean Contrasts and Simple Slopes for Message Credibility (Holm-Corrected Within Each Family)}}\label{tab:4}
\centering\footnotesize\setlength{\tabcolsep}{4pt}\renewcommand{\arraystretch}{1.18}
\begin{tabular}{L{0.41772\dimexpr\textwidth-40pt\relax}L{0.26582\dimexpr\textwidth-40pt\relax}L{0.16456\dimexpr\textwidth-40pt\relax}L{0.07595\dimexpr\textwidth-40pt\relax}L{0.07595\dimexpr\textwidth-40pt\relax}}
\toprule
Contrast & Estimate [95\% CI] & \textit{t} (\textit{df}) & Holm \textit{p} & \textit{d} or β \\
\midrule
\multicolumn{5}{@{}l}{\textit{Fidelity (pooled over disclosure)}} \\
Original − AI-high & 0.27 [−0.07, 0.61] & 1.90 (6.4) & .104 & 0.19 \\
Original − AI-low & 1.15 [0.81, 1.50] & 7.93 (7.3) & < .001 & 0.82 \\
AI-high − AI-low & 0.89 [0.55, 1.23] & 6.37 (6.1) & .001 & 0.63 \\
\multicolumn{5}{@{}l}{Disclosure (pooled over fidelity)} \\
No Labels − Labels & −0.06 [−0.36, 0.24] & −0.42 (151.2) & .673 & −0.05 \\
\multicolumn{5}{@{}l}{\textit{Disclosure (No Labels − Labels) within fidelity}} \\
Original & −0.35 [−0.67, −0.04] & −2.20 (150.7) & .088 & −0.25 \\
AI-high & 0.01 [−0.34, 0.35] & 0.04 (152.2) & .965 & 0.01 \\
AI-low & 0.15 [−0.20, 0.50] & 0.84 (148.0) & .801 & 0.11 \\
\multicolumn{5}{@{}l}{\textit{Fidelity within disclosure condition}} \\
No Labels: Original − AI-high & 0.09 [−0.26, 0.44] & 0.56 (9.9) & .587 & 0.06 \\
No Labels: Original − AI-low & 0.90 [0.54, 1.27] & 5.44 (12.2) & < .001 & 0.64 \\
No Labels: AI-high − AI-low & 0.82 [0.47, 1.16] & 5.29 (9.1) & < .001 & 0.58 \\
Labels: Original − AI-high & 0.45 [0.10, 0.79] & 2.90 (9.1) & .018 & 0.32 \\
Labels: Original − AI-low & 1.41 [1.05, 1.76] & 8.66 (11.1) & < .001 & 1.00 \\
Labels: AI-high − AI-low & 0.96 [0.61, 1.30] & 6.34 (8.4) & < .001 & 0.68 \\
\multicolumn{5}{@{}l}{\textit{Simple slope of AIAS-4 within fidelity (pooled over disclosure)}} \\
Original & 0.024 [−0.062, 0.111] & 0.55 (219.2) & .808 & .034 \\
AI-high & 0.037 [−0.050, 0.124] & 0.84 (219.2) & .808 & .051 \\
AI-low & 0.153 [0.066, 0.240] & 3.47 (219.3) & .002 & .214 \\
\bottomrule\end{tabular}
\par\vspace{4pt}\begin{minipage}{\textwidth}\footnotesize \textit{Note.} Contrasts from the primary model (Table~\ref{tab:3}), except the AIAS-4 simple slopes, which come from the moderation model (slope of credibility on AIAS-4, in scale points per AIAS point, averaged over the two disclosure conditions; β = standardised slope). Estimated marginal means are shown in Figures~\ref{fig:2} and~\ref{fig:3}. Negative disclosure contrasts indicate higher credibility in the Labels condition.\end{minipage}
\end{table*}

Disclosure had no main effect, \textit{F}(1, 151.2) = 0.18, \textit{p} = .673, \textit{sr}\textsuperscript{2} = .000 (No Labels − Labels = −0.06 [−0.36, 0.24], \textit{d} = −0.05; Table~\ref{tab:4}). H1 was not supported. However, disclosure interacted with fidelity, \textit{F}(2, 153.0) = 5.80, \textit{p} = .004, \textit{sr}\textsuperscript{2} = .003 (RQ3). The label descriptively raised the credibility of the original photographs, which carried the “Human-Made” label (Labels − No Labels = 0.35 [0.04, 0.66], \textit{t}(150.7) = 2.20, \textit{d} = 0.25), although this simple effect did not survive the Holm correction (\textit{p} = .088). The “AI-Generated” label did not detectably change the credibility of high-quality or low-quality AI images (Holm \textit{p} ≥ .801). As a result, originals were rated more credible than high-quality AI images only in the Labels condition (difference = 0.45, \textit{t}(9.1) = 2.90, Holm \textit{p} = .018) and not in the No Labels condition (difference = 0.09, \textit{t}(9.9) = 0.56, Holm \textit{p} = .587); low-quality AI images were rated lowest in both conditions (all Holm \textit{p} < .001; Table~\ref{tab:4}).

None of the covariates had a significant effect (presentation position, β = −.037, \textit{p} = .058; attitudes towards AI, β = .092 [−.014, .197], \textit{p} = .091; AI literacy, β = .015, \textit{p} = .782). Residuals were close to normal (skewness = −0.25, excess kurtosis = 0.18).

\subsection{Moderation by Attitudes Towards AI and AI Literacy (H5 and RQ2)}

The moderation model added the interactions of the two individual-difference scores with disclosure and fidelity (Table~\ref{tab:3}). Within this family of eight terms, only the fidelity × attitudes interaction was significant, \textit{F}(2, 1683.2) = 9.74, \textit{p} < .001, \textit{sr}\textsuperscript{2} = .005, Holm \textit{p} < .001. Figure~\ref{fig:3} shows the simple slopes. Attitudes towards AI predicted credibility for low-quality AI images (β = .214 [.092, .335], Holm \textit{p} = .002) but not for high-quality AI images (β = .051, Holm \textit{p} = .808) or original photographs (β = .034, Holm \textit{p} = .808). The attitude slopes did not depend on disclosure (disclosure × attitudes, \textit{p} = .559; three-way interaction, \textit{p} = .416). H5 was therefore supported only for low-quality AI images. AI literacy did not predict credibility and did not interact with disclosure or fidelity (all \textit{p} ≥ .163, Holm \textit{p} ≥ .975; RQ2). The results were unchanged with the 18-item literacy score (fidelity × attitudes, \textit{F}(2, 1683.2) = 9.14, \textit{p} < .001; all literacy terms \textit{p} ≥ .301).

\subsection{Robustness Check}

A 2 × 3 mixed ANOVA on the participants’ cell means gave the same pattern (Supplementary Table S2): fidelity, \textit{F}(1.90, 290.2) = 154.83, \textit{p} < .001, η\textsubscript{p}\textsuperscript{2} = .50; disclosure, \textit{F}(1, 153) = 0.25, \textit{p} = .620; disclosure × fidelity, \textit{F}(1.90, 290.2) = 6.97, \textit{p} = .001, η\textsubscript{p}\textsuperscript{2} = .04 (Greenhouse–Geisser corrected). Holm-corrected pairwise comparisons on the cell means declared all three fidelity differences significant (Supplementary Table S2), including originals versus high-quality AI images (difference = 0.27, \textit{t}(153) = 4.05, \textit{p} < .001), a difference that the mixed model, which tests it against the variability between pictures, did not support (Holm \textit{p} = .104).

\subsection{Visual Attention (H3, H4, RQ1 and RQ2)}

Figure~\ref{fig:4} shows visual attention to each AOI, and Table~\ref{tab:5} reports the gaze models. Faces received about 1.1 to 1.3 times, and bodies about 1.4 times, the viewing time expected from their share of the picture area (dwell density for originals, high-quality and low-quality AI images: face 1.09, 1.29 and 1.15; body 1.38, 1.43 and 1.37). Neither disclosure nor fidelity nor their interaction had a detectable effect on attention to any AOI (all Holm-corrected \textit{p} ≥ .77 across the four AOIs). The fidelity effect was not significant for any AOI (all \textit{p} ≥ .305; Table~\ref{tab:5}). The conclusions were the same without the play theme and with the raw shares (Supplementary Table S1). When AOI area was added to the raw-share models, it predicted the face share, \textit{F}(1, 8.7) = 12.30, \textit{p} = .007, and the body share, \textit{F}(1, 8.2) = 58.92, \textit{p} < .001, whereas fidelity remained non-significant. H3 and H4 were not supported.

\begin{table*}[!tp]
\caption{\textit{Mixed Models of Gaze Behaviour: Type III F-Tests per Area of Interest and Models of Attention to the Disclosure Label}}\label{tab:5}
\centering\footnotesize\setlength{\tabcolsep}{4pt}\renewcommand{\arraystretch}{1.18}
\begin{tabular}{L{0.33784\dimexpr\textwidth-48pt\relax}L{0.13514\dimexpr\textwidth-48pt\relax}L{0.12162\dimexpr\textwidth-48pt\relax}L{0.08108\dimexpr\textwidth-48pt\relax}L{0.05405\dimexpr\textwidth-48pt\relax}L{0.27027\dimexpr\textwidth-48pt\relax}}
\toprule
Effect & \textit{F} & \textit{df} & \textit{p} & \textit{sr}\textsuperscript{2} & Holm \textit{p} (across AOIs) \\
\midrule
\multicolumn{6}{@{}l}{\textit{Face (dwell density)}} \\
Disclosure condition & 0.06 & 1, 151.5 & .807 & .000 & 1.000 \\
Image fidelity & 1.46 & 2, 6.0 & .305 & .013 & 1.000 \\
Presentation position & 35.14 & 1, 1285.6 & < .001 & .018 & — \\
Calibration error & 2.74 & 1, 1422.5 & .098 & .002 & — \\
Disclosure × Fidelity & 0.16 & 2, 1647.7 & .850 & .000 & 1.000 \\
\multicolumn{6}{@{}l}{\textit{Body (dwell density)}} \\
Disclosure condition & 0.01 & 1, 150.6 & .923 & .000 & 1.000 \\
Image fidelity & 0.23 & 2, 9.0 & .796 & .001 & 1.000 \\
Presentation position & 17.28 & 1, 975.2 & < .001 & .010 & — \\
Calibration error & 0.11 & 1, 1067.9 & .738 & .000 & — \\
Disclosure × Fidelity & 1.48 & 2, 1647.2 & .228 & .001 & .911 \\
\multicolumn{6}{@{}l}{\textit{Text banner (empirical logit of the dwell share)}} \\
Disclosure condition & 0.04 & 1, 151.4 & .843 & .000 & 1.000 \\
Image fidelity & 0.55 & 2, 9.0 & .596 & .001 & 1.000 \\
Presentation position & 10.41 & 1, 174.2 & .001 & .004 & — \\
Calibration error & 0.09 & 1, 1725.7 & .770 & .000 & — \\
Disclosure × Fidelity & 0.57 & 2, 1647.9 & .568 & .000 & 1.000 \\
\multicolumn{6}{@{}l}{\textit{Whole picture (empirical logit of the dwell share)}} \\
Disclosure condition & 1.72 & 1, 149.7 & .192 & .006 & .768 \\
Image fidelity & 0.06 & 2, 8.9 & .940 & .000 & 1.000 \\
Presentation position & 0.43 & 1, 392.4 & .513 & .000 & — \\
Calibration error & 46.22 & 1, 1583.4 & < .001 & .035 & — \\
Disclosure × Fidelity & 0.16 & 2, 1645.7 & .856 & .000 & 1.000 \\
\multicolumn{6}{@{}l}{\textit{Disclosure label: share of trial time (Labels condition)}} \\
Image fidelity & 0.11 & 2, 8.7 & .896 & — & — \\
Presentation position & 4.23 & 1, 159.7 & .041 & — & — \\
Calibration error & 0.48 & 1, 598.7 & .491 & — & — \\
\multicolumn{6}{@{}l}{\textit{Disclosure label: dwell per look, log ms (Labels condition, trials with a look)}} \\
Image fidelity & 0.36 & 2, 9.1 & .710 & — & — \\
Presentation position & 0.58 & 1, 177.0 & .449 & — & — \\
Calibration error & 0.00 & 1, 145.1 & .997 & — & — \\
\multicolumn{6}{@{}l}{\textit{Disclosure label: looked at (≥ 100 ms) vs not, binomial GLMM (likelihood-ratio tests)}} \\
Image fidelity & χ² = 1.22 & 2 & .542 & — & — \\
Presentation position & χ² = 12.34 & 1 & < .001 & — & — \\
Calibration error & χ² = 0.94 & 1 & .331 & — & — \\
\bottomrule\end{tabular}
\par\vspace{4pt}\begin{minipage}{\textwidth}\footnotesize \textit{Note.} One linear mixed model per AOI: dwell density (share of picture-viewing time in the AOI divided by the AOI’s share of the picture area) for the face and body, and the empirical logit of the share of trial time for the banner and the whole picture (1,815 usable trials, 153 participants; random intercepts for participants and ad pictures, plus themes for the face; presentation position and calibration error z-scored). \textit{sr}\textsuperscript{2} = semi-partial \textit{R}\textsuperscript{2}; not computed for the label models. Holm correction across the four AOIs for each design effect. Sensitivity analyses (raw shares, without the play theme, raw shares with AOI area as a covariate) are in Table S1. Estimated marginal means are shown in Figure~\ref{fig:4}.\end{minipage}
\end{table*}

Attitudes towards AI and AI literacy did not predict attention either (RQ1 and RQ2; Table~\ref{tab:6}). With the two scores added to the AOI models, no coefficient was significant after the Holm correction (largest: attitudes towards AI and the banner, β = .130 [.005, .256], \textit{p} = .043, Holm \textit{p} = .173).

\begin{table*}[!tp]
\caption{\textit{Does Noticing the Label, or Attention to the Ad, Change Message Credibility, and Do Individual Differences Predict Attention? Contrasts and Coefficients From the Trial-Level Mixed Models}}\label{tab:6}
\centering\footnotesize\setlength{\tabcolsep}{4pt}\renewcommand{\arraystretch}{1.18}
\begin{tabular}{L{0.47573\dimexpr\textwidth-48pt\relax}L{0.21359\dimexpr\textwidth-48pt\relax}L{0.12621\dimexpr\textwidth-48pt\relax}L{0.03883\dimexpr\textwidth-48pt\relax}L{0.08738\dimexpr\textwidth-48pt\relax}L{0.05825\dimexpr\textwidth-48pt\relax}}
\toprule
Term & Estimate [95\% CI] & \textit{t} (\textit{df}) & \textit{p} & Holm \textit{p} & \textit{d} or β \\
\midrule
\multicolumn{6}{@{}l}{\textit{Labels condition: looked − not looked, within fidelity}} \\
Original & −0.16 [−0.43, 0.12] & −1.12 (635.2) & .264 & .791 & −0.11 \\
AI-high & −0.09 [−0.37, 0.18] & −0.67 (527.5) & .503 & 1.000 & −0.07 \\
AI-low & 0.00 [−0.27, 0.28] & 0.03 (590.5) & .972 & 1.000 & 0.00 \\
\multicolumn{6}{@{}l}{\textit{Exposure vs No label, within fidelity}} \\
Original: Label not looked − No label & 0.35 [0.02, 0.68] & 2.12 (173.3) & .036 & .214 & 0.25 \\
Original: Label looked − No label & 0.28 [−0.08, 0.64] & 1.52 (231.1) & .130 & .652 & 0.20 \\
AI-high: Label not looked − No label & −0.01 [−0.37, 0.35] & −0.05 (166.8) & .957 & 1.000 & −0.01 \\
AI-high: Label looked − No label & −0.08 [−0.46, 0.31] & −0.38 (222.0) & .702 & 1.000 & −0.05 \\
AI-low: Label not looked − No label & −0.17 [−0.54, 0.20] & −0.93 (164.8) & .356 & 1.000 & −0.12 \\
AI-low: Label looked − No label & −0.14 [−0.53, 0.25] & −0.71 (201.7) & .480 & 1.000 & −0.10 \\
\multicolumn{6}{@{}l}{\textit{Attention as predictor of credibility (within- and between-person terms, z-scored; Holm across 6)}} \\
Face dwell density, within-person & 0.014 [−0.042, 0.069] & 0.48 (1579.5) & .629 & 1.000 & .009 \\
Face dwell density, between-person & −0.007 [−0.203, 0.189] & −0.07 (145.9) & .943 & 1.000 & −.005 \\
Banner (empirical logit), within-person & 0.025 [−0.027, 0.078] & 0.94 (1610.6) & .346 & 1.000 & .017 \\
Banner (empirical logit), between-person & −0.033 [−0.229, 0.162] & −0.33 (145.4) & .738 & 1.000 & −.022 \\
Label share of trial time, within-person & 0.016 [−0.034, 0.065] & 0.62 (1595.1) & .534 & 1.000 & .010 \\
Label share of trial time, between-person & 0.129 [−0.034, 0.292] & 1.55 (153.5) & .122 & .734 & .085 \\
\multicolumn{6}{@{}l}{\textit{AIAS-4 and AI literacy (z-scored) as predictors of attention, per AOI (Holm across 4 AOIs per covariate)}} \\
AIAS-4 → face dwell density & −0.067 [−0.144, 0.009] & −1.72 (148.6) & .087 & .262 & −.090 \\
AI literacy → face dwell density & 0.051 [−0.026, 0.128] & 1.31 (148.6) & .193 & .772 & .069 \\
AIAS-4 → body dwell density & −0.009 [−0.068, 0.051] & −0.28 (147.7) & .779 & 1.000 & −.013 \\
AI literacy → body dwell density & −0.038 [−0.098, 0.022] & −1.24 (147.9) & .218 & .772 & −.058 \\
AIAS-4 → banner (empirical logit) & 0.181 [0.007, 0.355] & 2.04 (148.7) & .043 & .173 & .130 \\
AI literacy → banner (empirical logit) & −0.037 [−0.211, 0.138] & −0.41 (148.7) & .682 & 1.000 & −.026 \\
AIAS-4 → whole picture (empirical logit) & 0.006 [−0.136, 0.149] & 0.09 (147.0) & .929 & 1.000 & .005 \\
AI literacy → whole picture (empirical logit) & −0.004 [−0.147, 0.138] & −0.06 (147.0) & .951 & 1.000 & −.004 \\
\bottomrule\end{tabular}
\par\vspace{4pt}\begin{minipage}{\textwidth}\footnotesize \textit{Note.} Labels-condition model: credibility \textasciitilde{} Fidelity × Looked + participant's share of ads with a look + AIAS-4 + AI literacy + position (955 trials, 81 participants; Fidelity × Looked \textit{F}(2, 473.5) = 0.38, \textit{p} = .685). Exposure model: credibility \textasciitilde{} Fidelity × Exposure (No label / label not looked / label looked) + covariates (1,815 trials, 153 participants; Fidelity × Exposure \textit{F}(4, 283.8) = 2.78, \textit{p} = .027); contrasts are against the No-Labels control within each fidelity level. Attention coefficients are from the primary credibility model augmented with z-scored within-person-centred (trial deviation from the participant's mean) and between-person (participant mean) terms for face dwell density, the banner empirical logit and the label share of trial time, in scale points per SD. AIAS-4 and AI literacy coefficients come from the AOI models of Table~\ref{tab:5} with the two z-scored covariates added, in units of the AOI measure per SD. β = standardised coefficient. Looking at the label was not experimentally assigned, so the looked/not-looked comparisons are observational.\end{minipage}
\end{table*}

\subsection{The Disclosure Label: Noticing, Duration and Consequences (RQ4)}

\begin{figure*}[!tp]\centering
\includegraphics[width=0.88\textwidth]{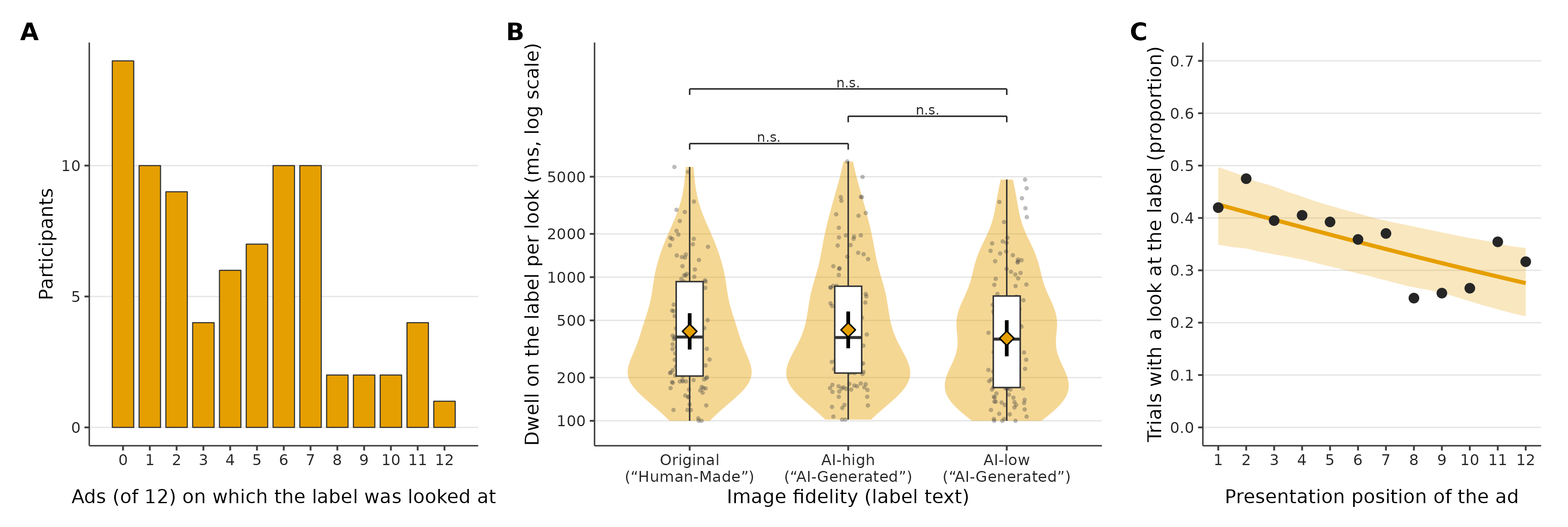}
\caption{\textit{Attention to the Disclosure Label in the Labels Condition}. \textit{Note.} Gaze subsample of the Labels condition (\textit{n} = 81 participants, 955 usable trials). A look at the label is defined as at least 100 ms of accumulated gaze inside the label strip on a given advertisement. (A) Number of the 12 advertisements on which each participant looked at the label (83\% of participants looked at it on at least one advertisement). (B) Dwell time on the label per look (one dot per trial with a look, \textit{n} = 339; log scale) by image fidelity (the label read “Human-Made” on original photographs and “AI-Generated” on both AI versions); violins and boxes as in Figure~\ref{fig:2}; diamonds are the geometric means and 95\% CIs from a linear mixed model on log dwell (fidelity: \textit{F}(2, 9.1) = 0.36, \textit{p} = .710); brackets are the Holm-corrected pairwise contrasts (n.s. = not significant). (C) Proportion of trials with a look at the label by presentation position (dots: observed; line and band: population-averaged probabilities and 95\% CIs from a binomial generalised linear mixed model, averaged over fidelity and integrated over the participant and picture random effects; position: likelihood-ratio χ²(1) = 12.34, \textit{p} < .001; fidelity: χ²(2) = 1.22, \textit{p} = .542).}\label{fig:5}
\end{figure*}

Table~\ref{tab:2} summarises attention to the label in the Labels condition. A look of at least 100 ms occurred on 35.5\% of the trials. Most participants (82.7\%) looked at the label on at least one advertisement, but on average they looked at it on only 36\% of their advertisements (\textit{SD} = 29; 14 participants never looked at it). When the label was looked at, the dwell was short (\textit{Mdn} = 380 ms), spread over 2.6 visits on average. The “Human-Made” and “AI-Generated” labels were looked at equally often (35.5\% of trials each; odds ratio = 1.03 [0.72, 1.47], \textit{p} = .888). Controlling for the area of the label AOI, which was drawn larger for the “AI-Generated” label, did not change this comparison (odds ratio = 1.04). The probability of a look declined over the session, likelihood-ratio χ²(1) = 12.34, \textit{p} < .001, but did not differ by fidelity, χ²(2) = 1.22, \textit{p} = .542 (Figure~\ref{fig:5}; Table~\ref{tab:5}).

\begin{figure*}[!tp]\centering
\includegraphics[width=0.88\textwidth]{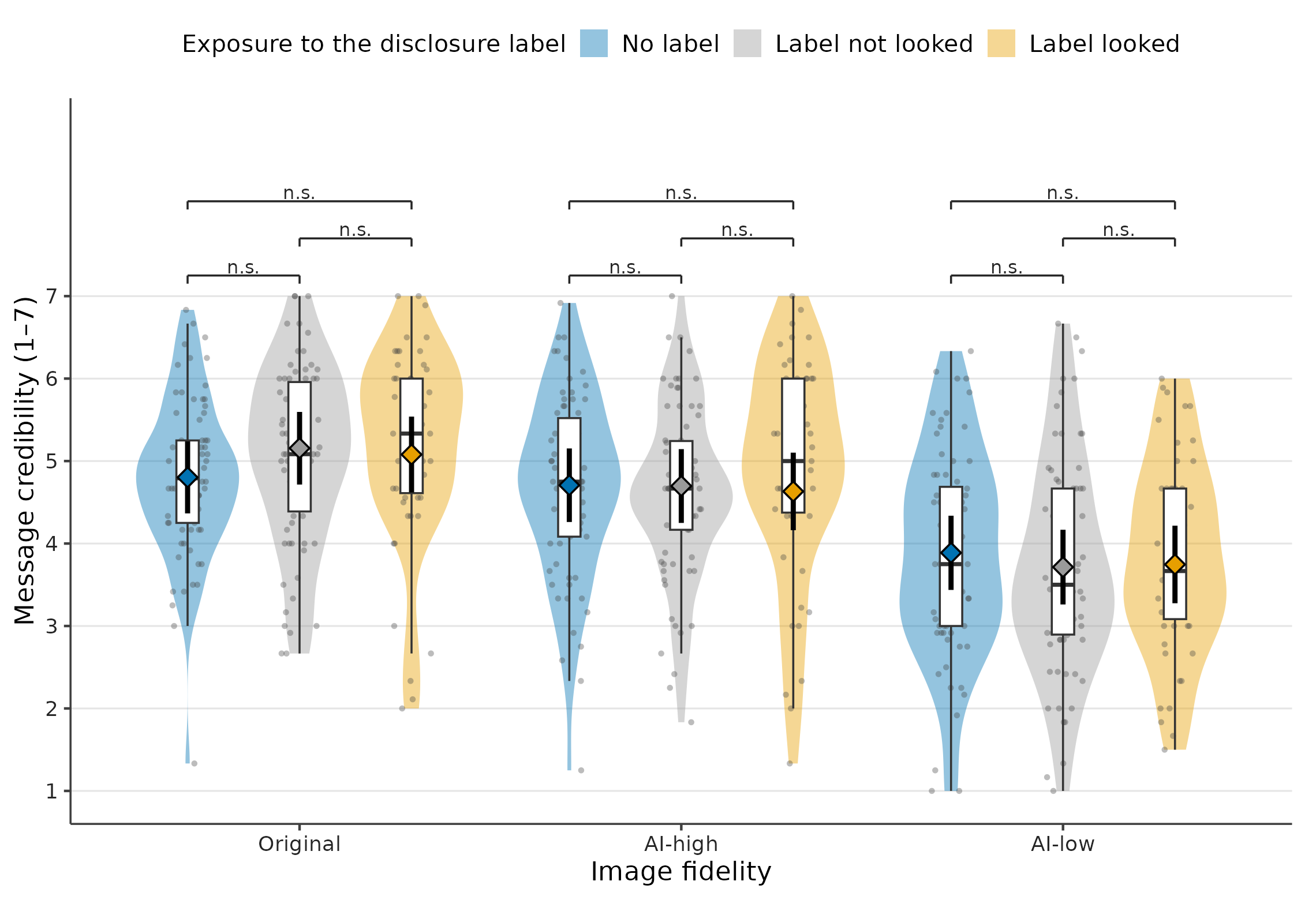}
\caption{\textit{Message Credibility by Image Fidelity and Exposure to the Disclosure Label}. \textit{Note.} Exposure levels: no label on screen (No Labels condition), label on screen but not looked at, and label looked at (≥ 100 ms of gaze; Labels condition). Participant means over the advertisements of each cell (gaze subsample; a participant in the Labels condition contributes to the looked and not-looked cells according to the advertisements on which the label was fixated), with violins, dots, boxes and model diamonds (EMMs and 95\% CIs) as in Figure~\ref{fig:2}. Brackets within each fidelity level: label not looked vs. no label and label looked vs. no label (exposure model, Holm across the six control contrasts) and looked vs. not looked (Labels-condition model, Holm across three); n.s. = not significant. Exposure: \textit{F}(2, 275.3) = 0.13, \textit{p} = .878; fidelity × exposure: \textit{F}(4, 283.8) = 2.78, \textit{p} = .027. Looking at the label was not experimentally assigned, so differences between the looked and not-looked cells are observational.}\label{fig:6}
\end{figure*}

Whether the label was looked at made no detectable difference to its effect on credibility (Table~\ref{tab:6}). In the Labels condition, the fidelity × looked interaction was not significant, \textit{F}(2, 473.5) = 0.38, \textit{p} = .685, and the looked − not-looked differences were small within each fidelity level (all Holm \textit{p} ≥ .791). Participants who looked at the label on a larger share of their advertisements gave somewhat higher credibility ratings overall (\textit{F}(1, 85.4) = 5.98, \textit{p} = .016); this between-person association is observational. The exposure model with the No Labels control (Figure~\ref{fig:6}) showed a fidelity × exposure interaction, \textit{F}(4, 283.8) = 2.78, \textit{p} = .027, but no main effect of exposure, \textit{F}(2, 275.3) = 0.13, \textit{p} = .878. The rise in credibility for original photographs with the “Human-Made” label was similar whether the label was looked at (0.28) or not (0.35), and none of the six contrasts against the No Labels control survived the Holm correction (Holm \textit{p} ≥ .214).

\subsection{Does Attention Predict Credibility? (RQ5)}

In the primary credibility model with the within- and between-person attention terms added (Table~\ref{tab:6}), no term was significant. The largest was the between-person share of trial time on the label, β = .085 [−.022, .193], \textit{p} = .122, Holm \textit{p} = .734, and all other terms had |β| ≤ .022 (all \textit{p} ≥ .346). Where viewers looked did not predict how credible they found the advertisement.

\section{Discussion}

The present study aimed to examine how an AI-disclosure label and image fidelity affect the credibility of health advertisements and how people view them. Overall, low-quality AI images were rated as less credible than original photographs and high-quality AI images, the label had no main effect, and neither factor detectably changed where participants looked. This suggests that participants judged the advertisements mainly by what they saw in the image, not by what they were told about its source.

\subsection{Image Fidelity Shaped Credibility}

Image fidelity had the strongest effect on credibility. The clearest test of fidelity, the comparison between the two AI levels, which were designed to differ only in fidelity, favoured the high-quality images. Original photographs and high-quality AI images received similar ratings. Their small difference was not reliable when tested against the variability between pictures, the appropriate test for generalising beyond the stimuli \parencite{ref30}, although it was significant when the 12 pictures were treated as fixed. They are therefore similar but not demonstrably equivalent. Although perceived origin was not measured here, the similar ratings agree with evidence that people often cannot tell AI-generated faces from photographs \parencite{ref41,ref45}.

Low-quality AI images were clearly penalised, and this is the most robust part of the fidelity effect. Their flaws match the artefacts that make AI images detectable \parencite{ref31} and may have lowered credibility through lower processing fluency \parencite{ref53}, the uncanny valley effect \parencite{ref14} or algorithm aversion \parencite{ref15}. We postulate that these artefacts sent two signals: that the image was made by AI and that the sender was careless, both of which bear on message credibility \parencite{ref4}.

Earlier studies found human-made images more credible than AI-generated images without varying fidelity \parencite{ref10,ref43,ref64}. In the present study, the difference between original photographs and AI images came mainly from the low-quality versions. This suggests that some earlier differences may reflect visible flaws rather than AI origin itself.

\subsection{Disclosure Labels Did Little}

H1 concerned the labelling condition as a whole, in which original photographs had a “Human-Made” label and AI-generated images had an “AI-Generated” label. Contrary to H1, advertisements shown with a label were not rated as less credible than the same advertisements shown without a label. This agrees with studies in which labels left the effects of AI-generated content unchanged \parencite{ref1,ref20,ref35,ref36}. The official campaign banner may have made the advertisements credible on their own. The label may also have had two opposite effects, raising persuasion knowledge and signalling transparency \parencite{ref19,ref33}, which may have balanced out in a non-commercial health message.

Although the label had no main effect, it interacted with fidelity (RQ3). The “Human-Made” label raised the credibility of original photographs descriptively, but this simple effect was not significant after the Holm correction, and the “AI-Generated” label did not change the credibility of AI images. Because every advertisement in the Labels condition carried a label, the pattern is closer to an explicit authenticity cue than to the implied authenticity \parencite{ref49} or implied truth \parencite{ref50} effects. This pattern is a hypothesis for a replication with a label-only design (i.e., the same images shown with a “Human-Made” label, an “AI-Generated” label or no label).

Moreover, the pattern did not depend on whether the label was looked at. This differs from research on brand-placement disclosures, which helped viewers recognise advertising only when they had looked at the disclosure \parencite{ref11}. A large label in a fixed position can be read through parafoveal vision (i.e., vision just outside the point of fixation). In addition, the 77-pixel label strip was smaller than the median calibration error of about 125 pixels, so some looks were probably missed.

The label results fit the cue account outlined in the Introduction. When the image looked like a photograph, the textual source cue added little, even for high-quality AI images, which were made without visible artefacts. When the image showed visible flaws, the flaws dominated, and the “AI-Generated” label may only have confirmed what they revealed \parencite{ref31}.

\subsection{Attention Was Not Diagnostic}

We found no detectable effect of the label or of fidelity on gaze allocation within the areas of interest, so H3 and H4 were not supported. This agrees with \textcite{ref12}, who found that attributing art to AI altered ratings but not eye movements, and with a review that found no consistent gaze pattern for AI-generated content \parencite{ref55}. In the current study, low-quality AI images were rated much lower, but they were not looked at for longer. One possible reason is that participants viewed each advertisement freely for 30 s and were asked to evaluate it, not to detect AI. Attention also did not predict credibility (RQ5).

The label itself received limited attention. It was looked at on about one third of trials, and 14 participants never looked at it, in line with evidence that the position and wording of a disclosure determine whether it is noticed \parencite{ref66}. The present data show that a label cannot be assumed to be seen just because it is on the screen, so studies of label effects should record whether the label is looked at and, because looking does not guarantee processing \parencite{ref8}, test whether it was recognised.

\subsection{Individual Differences}

Attitudes towards AI were related to credibility only for low-quality AI images. For these images, more positive attitudes predicted higher credibility. H5 was therefore only partly supported. Attitudes shape responses to AI-generated content in other domains too \parencite{ref17,ref23,ref42}, but here they mattered only for low-quality AI images, whose visible flaws signal AI origin, not when the “AI-Generated” label stated it. Attitudes may therefore engage only once the AI origin is perceptible. They also did not predict attention (RQ1), so they seem to affect how the content is interpreted, not how it is viewed.

AI literacy did not predict credibility or attention, and it did not interact with disclosure or fidelity (RQ2). This null may reflect a construct that is still being defined \parencite{ref39,ref52} and the modest reliability of the scale in this student sample \parencite{ref28}. However, the main reason may be the task. Literacy helped people judge AI-generated or manipulated images that carried misinformation \parencite{ref24,ref57}, whereas the present advertisements carried a genuine message from an official campaign, which left literacy nothing to catch.

\subsection{Practical Implications}

The findings have practical implications, to be read with the limitations below in mind, as they rest on a student sample, one vaccination campaign and one label design. For health communicators, a well-made AI image does not seem to reduce credibility, but a flawed one does. Checking the fidelity of AI-generated images therefore matters more than choosing between AI images and photographs. Images with visible artefacts should not be used in health campaigns. For regulators, an “AI-Generated” label alone did not reduce the credibility of high-quality AI images, and label designs should be tested for noticing before they are required.

\subsection{Limitations and Future Directions}

The study used crossed random effects so that the conclusions can be generalised beyond the 12 advertisements, manipulated fidelity with identical text and layout, and measured whether the label was looked at.

The limitations identify seven directions for future research. First, the participants were young, educated students recruited by convenience sampling at a single institution. Future research should include older and less AI-exposed audiences, whose attitudes towards AI shape how they evaluate AI-generated media \parencite{ref27}. Second, the stimuli were 12 advertisements from four themes of one vaccination campaign, so the fidelity tests of gaze rest on 12 pictures, and more themes and sources are needed. Third, the fidelity factor combined image origin and image quality, and only the comparison between high-quality and low-quality AI images isolates quality. Subsequent studies should cross origin with quality, rate the realism of each image, and ask whether participants believe it is AI-generated. Fourth, only one label design was tested, in one position and with one wording, although position, wording and design affect whether disclosures are noticed and trusted \parencite{ref21,ref66}, so these should be varied. Fifth, gaze was recorded with webcam eye tracking, which misses small effects that laboratory systems detect \parencite{ref59}, so the label analyses should be repeated with a laboratory eye tracker or a gaze-contingent design. Sixth, credibility was the only outcome, and vaccination intentions, sharing and recall should be added \parencite{ref35}. Seventh, consent was obtained under partial disclosure and no suspicion probe was included, so future studies should add one.

\subsection{Conclusion}

In the present study, image fidelity rather than disclosure shaped the credibility of AI-generated health advertisements, and attitudes towards AI mattered only for low-quality AI images, whose visible flaws signal their origin. For health communicators, image fidelity therefore matters more than image origin, and for regulators, an “AI-Generated” label did not change how high-quality AI images were received, whether or not it was looked at. A replication with a label-only design and a laboratory eye tracker should test the “Human-Made” label and whether noticing a label changes its effect.

\section*{Data Availability Statement}
The data, analysis code (R and Python), stimuli and materials are openly available on the Open Science Framework at \url{https://doi.org/10.17605/OSF.IO/MBTPR}.

\section*{Funding Statement}
This research received no external funding.

\section*{Conflict of Interest Disclosure}
The authors declare no conflicts of interest.

\section*{Ethics Approval Statement}
The study was approved by the Ad hoc Ethics Committee of the Department of Psychology, The American College of Greece (approval of 6 February 2026).

\section*{Participant Consent Statement}
Participants gave written informed consent under partial disclosure (the use of AI-generated images and the label manipulation were explained at debriefing); all participants were fully debriefed.

\section*{Acknowledgements}
We thank the students of The American College of Greece who took part.

During the preparation of this work the authors used Anthropic Claude (Claude app; September–December 2026) to assist with organising the literature, coding of the analysis scripts, language refinement, and manuscript editing. The authors reviewed, verified, and edited all outputs and take full responsibility for the content of this work. Generative AI tools are not authors and received no CRediT roles.

\section*{Author Contributions (CRediT)}
Conceptualization, A.K.-A. and P.K.; methodology, A.K.-A. and P.K.; software, P.K.; validation, A.K.-A., C.N. and P.K.; formal analysis, P.K.; investigation, A.K.-A., E.R. and P.K.; resources, C.N. and P.K.; data curation, A.K.-A., E.R. and P.K.; writing—original draft preparation, A.K.-A., E.R. and P.K.; writing—review and editing, A.K.-A., E.R., C.N. and P.K.; visualization, P.K.; supervision, P.K.; project administration, C.N. and P.K.; funding acquisition, P.K. All authors have read and agreed to the published version of the manuscript.

\section*{Author identifiers}
ORCID iDs: A.K.-A., \url{https://orcid.org/0009-0004-3389-8010}; E.R., \url{https://orcid.org/0009-0000-0047-778X}; C.N., \url{https://orcid.org/0000-0002-2628-6014}; P.K., \url{https://orcid.org/0000-0002-2914-1064}.

\printbibliography[title={References}]

@article{ref1,
  author = {Alber, J. M. and Askay, D. and Dhillon, A. and Sandoval, L. and Ramos, S. and Santilena, K.},
  title = {{AI awareness and tobacco policy messaging among US adults: Electronic experimental study}},
  date = {2025},
  journaltitle = {JMIR AI},
  volume = {4},
  pages = {e72987},
  doi = {10.2196/72987},
  langid = {english},
}

@article{ref2,
  author = {Altay, S. and Gilardi, F.},
  title = {{People are skeptical of headlines labeled as AI-generated, even if true or human-made, because they assume full AI automation}},
  date = {2024},
  journaltitle = {PNAS Nexus},
  volume = {3},
  number = {10},
  pages = {pgae403},
  doi = {10.1093/pnasnexus/pgae403},
  langid = {english},
}

@article{ref3,
  author = {Anwyl-Irvine, A. L. and Massonnié, J. and Flitton, A. and Kirkham, N. and Evershed, J. K.},
  title = {{Gorilla in our midst: An online behavioral experiment builder}},
  date = {2020},
  journaltitle = {Behavior Research Methods},
  volume = {52},
  number = {1},
  pages = {388--407},
  doi = {10.3758/s13428-019-01237-x},
  langid = {english},
}

@article{ref4,
  author = {Appelman, A. and Sundar, S. S.},
  title = {{Measuring message credibility}},
  date = {2016},
  journaltitle = {Journalism \& Mass Communication Quarterly},
  volume = {93},
  number = {1},
  pages = {59--79},
  doi = {10.1177/1077699015606057},
  langid = {english},
}

@article{ref5,
  author = {Baek, T. H. and Kim, J. and Kim, J. H.},
  title = {{Effect of disclosing AI-generated content on prosocial advertising evaluation}},
  date = {2026},
  journaltitle = {International Journal of Advertising},
  volume = {45},
  number = {1},
  pages = {171--192},
  doi = {10.1080/02650487.2024.2401319},
  langid = {english},
}

@article{ref6,
  author = {Barr, D. J. and Levy, R. and Scheepers, C. and Tily, H. J.},
  title = {{Random effects structure for confirmatory hypothesis testing: Keep it maximal}},
  date = {2013},
  journaltitle = {Journal of Memory and Language},
  volume = {68},
  number = {3},
  pages = {255--278},
  doi = {10.1016/j.jml.2012.11.001},
  langid = {english},
}

@article{ref7,
  author = {Bates, D. and Mächler, M. and Bolker, B. and Walker, S.},
  title = {{Fitting linear mixed-effects models using lme4}},
  date = {2015},
  journaltitle = {Journal of Statistical Software},
  volume = {67},
  number = {1},
  pages = {1--48},
  doi = {10.18637/jss.v067.i01},
  langid = {english},
}

@article{ref8,
  author = {Beanland, V. and Pammer, K.},
  title = {{Looking without seeing or seeing without looking? Eye movements in sustained inattentional blindness}},
  date = {2010},
  journaltitle = {Vision Research},
  volume = {50},
  number = {10},
  pages = {977--988},
  doi = {10.1016/j.visres.2010.02.024},
  langid = {english},
}

@article{ref9,
  author = {Beckmann, S. A. and Link, E. and Bachl, M.},
  title = {{“ChatGPT, is the influenza vaccination useful?” Comparing perceived argument strength and correctness of pro-vaccination-arguments from AI and medical experts}},
  date = {2025},
  journaltitle = {Journal of Science Communication},
  volume = {24},
  number = {2},
  doi = {10.22323/2.24020204},
  langid = {english},
}

@article{ref10,
  author = {Belanche, D. and Ibáñez-Sánchez, S. and Jordán, P. and Matas, S.},
  title = {{Customer reactions to generative AI vs. real images in high-involvement and hedonic services}},
  date = {2025},
  journaltitle = {International Journal of Information Management},
  volume = {85},
  pages = {102954},
  doi = {10.1016/j.ijinfomgt.2025.102954},
  langid = {english},
}

@article{ref11,
  author = {Boerman, S. C. and van Reijmersdal, E. A. and Neijens, P. C.},
  title = {{Using eye tracking to understand the effects of brand placement disclosure types in television programs}},
  date = {2015},
  journaltitle = {Journal of Advertising},
  volume = {44},
  number = {3},
  pages = {196--207},
  doi = {10.1080/00913367.2014.967423},
  langid = {english},
}

@article{ref12,
  author = {Cunningham, C. V. and Radvansky, G. A. and Brockmole, J. R.},
  title = {{Human creativity versus artificial intelligence: Source attribution, observer attitudes, and eye movements while viewing visual art}},
  date = {2025},
  journaltitle = {Frontiers in Psychology},
  volume = {16},
  pages = {1509974},
  doi = {10.3389/fpsyg.2025.1509974},
  langid = {english},
}

@article{ref13,
  author = {Diel, A. and Lalgi, T. and Schröter, I. C. and MacDorman, K. F. and Teufel, M. and Bäuerle, A.},
  title = {{Human performance in detecting deepfakes: A systematic review and meta-analysis of 56 papers}},
  date = {2024},
  journaltitle = {Computers in Human Behavior Reports},
  volume = {16},
  pages = {100538},
  doi = {10.1016/j.chbr.2024.100538},
  langid = {english},
}

@article{ref14,
  author = {Diel, A. and Weigelt, S. and MacDorman, K. F.},
  title = {{A meta-analysis of the uncanny valley's independent and dependent variables}},
  date = {2022},
  journaltitle = {ACM Transactions on Human-Robot Interaction},
  volume = {11},
  number = {1},
  pages = {1--33},
  doi = {10.1145/3470742},
  langid = {english},
}

@article{ref15,
  author = {Dietvorst, B. J. and Simmons, J. P. and Massey, C.},
  title = {{Algorithm aversion: People erroneously avoid algorithms after seeing them err}},
  date = {2015},
  journaltitle = {Journal of Experimental Psychology: General},
  volume = {144},
  number = {1},
  pages = {114--126},
  doi = {10.1037/xge0000033},
  langid = {english},
}

@article{ref16,
  author = {Dunn, M. J. and Alexander, R. G. and Amiebenomo, O. M. and Arblaster, G. and Atan, D. and Erichsen, J. T. and Ettinger, U. and Giardini, M. E. and Gilchrist, I. D. and Hamilton, R. and Hessels, R. S. and Hodgins, S. and Hooge, I. T. C. and Jackson, B. S. and Lee, H. and Macknik, S. L. and Martinez-Conde, S. and Mcilreavy, L. and Muratori, L. M. and Niehorster, D. C. and Nyström, M. and Otero-Millan, J. and Schlüssel, M. M. and Self, J. E. and Singh, T. and Smyrnis, N. and Sprenger, A.},
  title = {{Minimal reporting guideline for research involving eye tracking (2023 edition)}},
  date = {2024},
  journaltitle = {Behavior Research Methods},
  volume = {56},
  number = {5},
  pages = {4351--4357},
  doi = {10.3758/s13428-023-02187-1},
  langid = {english},
}

@article{ref17,
  author = {Eom, D. and Middleton, L. and Luo, S. and Li, N. and Brossard, D.},
  title = {{Familiarity matters: Examining the effects of AI-generated images on science information credibility}},
  date = {2025},
  journaltitle = {Science Communication},
  howpublished = {Advance online publication},
  doi = {10.1177/10755470251380116},
  langid = {english},
}

@incollection{ref18,
  author = {Frank, J. and Herbert, F. and Ricker, J. and Schönherr, L. and Eisenhofer, T. and Fischer, A. and Dürmuth, M. and Holz, T.},
  title = {{A representative study on human detection of artificially generated media across countries}},
  date = {2024},
  booktitle = {{2024 IEEE Symposium on Security and Privacy (SP)}},
  pages = {55--73},
  doi = {10.1109/sp54263.2024.00159},
  langid = {english},
}

@article{ref19,
  author = {Friestad, M. and Wright, P.},
  title = {{The persuasion knowledge model: How people cope with persuasion attempts}},
  date = {1994},
  journaltitle = {Journal of Consumer Research},
  volume = {21},
  number = {1},
  pages = {1--31},
  doi = {10.1086/209380},
  langid = {english},
}

@article{ref20,
  author = {Gallegos, I. O. and Shani, C. and Shi, W. and Bianchi, F. and Gainsburg, I. and Jurafsky, D. and Willer, R.},
  title = {{Labeling messages as AI-generated does not reduce their persuasive effects}},
  date = {2026},
  journaltitle = {PNAS Nexus},
  volume = {5},
  number = {2},
  pages = {pgag008},
  doi = {10.1093/pnasnexus/pgag008},
  langid = {english},
}

@incollection{ref21,
  author = {Gamage, D. and Sewwandi, D. and Zhang, M. and Bandara, A. K.},
  title = {{Labeling synthetic content: User perceptions of label designs for AI-generated content on social media}},
  date = {2025},
  booktitle = {{Proceedings of the 2025 CHI Conference on Human Factors in Computing Systems}},
  pages = {1--29},
  doi = {10.1145/3706598.3713171},
  langid = {english},
}

@article{ref22,
  author = {Grassini, S.},
  title = {{Development and validation of the AI attitude scale (AIAS-4): A brief measure of general attitude toward artificial intelligence}},
  date = {2023},
  journaltitle = {Frontiers in Psychology},
  volume = {14},
  pages = {1191628},
  doi = {10.3389/fpsyg.2023.1191628},
  langid = {english},
}

@article{ref23,
  author = {Grassini, S. and Koivisto, M.},
  title = {{Understanding how personality traits, experiences, and attitudes shape negative bias toward AI-generated artworks}},
  date = {2024},
  journaltitle = {Scientific Reports},
  volume = {14},
  number = {1},
  pages = {4113},
  doi = {10.1038/s41598-024-54294-4},
  langid = {english},
}

@article{ref24,
  author = {Guo, S. and Swire-Thompson, B. and Hu, X.},
  title = {{Specific media literacy tips improve AI-generated visual misinformation discernment}},
  date = {2025},
  journaltitle = {Cognitive Research: Principles and Implications},
  volume = {10},
  number = {1},
  pages = {38},
  doi = {10.1186/s41235-025-00648-z},
  langid = {english},
}

@article{ref25,
  author = {Hartmann, J. and Exner, Y. and Domdey, S.},
  title = {{The power of generative marketing: Can generative AI create superhuman visual marketing content?}},
  date = {2025},
  journaltitle = {International Journal of Research in Marketing},
  volume = {42},
  number = {1},
  pages = {13--31},
  doi = {10.1016/j.ijresmar.2024.09.002},
  langid = {english},
}

@article{ref26,
  author = {Holm, S.},
  title = {{A simple sequentially rejective multiple test procedure}},
  date = {1979},
  journaltitle = {Scandinavian Journal of Statistics},
  volume = {6},
  number = {2},
  pages = {65--70},
  langid = {english},
}

@article{ref27,
  author = {Huh, E. and Merz, P. and von Sikorski, C.},
  title = {{How Americans evaluate fully AI-generated news presented by AI news anchors: The interplay of AI attitudes, political ideology, and prior issue attitudes}},
  date = {2026},
  journaltitle = {Computers in Human Behavior: Artificial Humans},
  volume = {9},
  pages = {100388},
  doi = {10.1016/j.chbah.2026.100388},
  langid = {english},
}

@article{ref28,
  author = {Hwang, H. S. and Zhu, L. C. and Cui, Q.},
  title = {{Development and validation of a digital literacy scale in the artificial intelligence era for college students}},
  date = {2023},
  journaltitle = {KSII Transactions on Internet and Information Systems},
  volume = {17},
  number = {8},
  pages = {2241--2258},
  doi = {10.3837/tiis.2023.08.016},
  langid = {english},
}

@incollection{ref29,
  author = {Jang, E. and Lee, H. M. and Lee, S. and Jung, Y. and Sundar, S. S.},
  title = {{Too good to be false: How photorealism promotes susceptibility to misinformation}},
  date = {2025},
  booktitle = {{Proceedings of the Extended Abstracts of the CHI Conference on Human Factors in Computing Systems}},
  pages = {1--8},
  doi = {10.1145/3706599.3719796},
  langid = {english},
}

@article{ref30,
  author = {Judd, C. M. and Westfall, J. and Kenny, D. A.},
  title = {{Treating stimuli as a random factor in social psychology: A new and comprehensive solution to a pervasive but largely ignored problem}},
  date = {2012},
  journaltitle = {Journal of Personality and Social Psychology},
  volume = {103},
  number = {1},
  pages = {54--69},
  doi = {10.1037/a0028347},
  langid = {english},
}

@incollection{ref31,
  author = {Kamali, N. and Nakamura, K. and Kumar, A. and Chatzimparmpas, A. and Hullman, J. and Groh, M.},
  title = {{Characterizing photorealism and artifacts in diffusion model-generated images}},
  date = {2025},
  booktitle = {{Proceedings of the 2025 CHI Conference on Human Factors in Computing Systems}},
  pages = {1--26},
  doi = {10.1145/3706598.3713962},
  langid = {english},
}

@article{ref32,
  author = {Kätsyri, J. and Förger, K. and Mäkäräinen, M. and Takala, T.},
  title = {{A review of empirical evidence on different uncanny valley hypotheses: Support for perceptual mismatch as one road to the valley of eeriness}},
  date = {2015},
  journaltitle = {Frontiers in Psychology},
  volume = {6},
  pages = {390},
  doi = {10.3389/fpsyg.2015.00390},
  langid = {english},
}

@article{ref33,
  author = {Koning, B. and Voorveld, H. A. M.},
  title = {{Disclaimer! This content is AI-generated: How AI-disclosures influence trust in advertisements and organizations}},
  date = {2025},
  journaltitle = {Journal of Interactive Advertising},
  volume = {25},
  number = {3},
  pages = {240--253},
  doi = {10.1080/15252019.2025.2554149},
  langid = {english},
}

@article{ref34,
  author = {Lakens, D. and Caldwell, A. R.},
  title = {{Simulation-based power analysis for factorial analysis of variance designs}},
  date = {2021},
  journaltitle = {Advances in Methods and Practices in Psychological Science},
  volume = {4},
  number = {1},
  eid = {2515245920951503},
  doi = {10.1177/2515245920951503},
  langid = {english},
}

@article{ref35,
  author = {Leung, J. and Sun, T. and Stjepanović, D. and Vu, G. and Yimer, T. and Connor, J. P. and Hall, W. and Chan, G. C. K.},
  title = {{Generative artificial intelligence with youth codesign to create vaping awareness advertisements}},
  date = {2025},
  journaltitle = {JAMA Network Open},
  volume = {8},
  number = {7},
  pages = {e2514040},
  doi = {10.1001/jamanetworkopen.2025.14040},
  langid = {english},
}

@article{ref36,
  author = {Li, F. and Yang, Y.},
  title = {{Impact of artificial intelligence–generated content labels on perceived accuracy, message credibility, and sharing intentions for misinformation: Web-based, randomized, controlled experiment}},
  date = {2024},
  journaltitle = {JMIR Formative Research},
  volume = {8},
  pages = {e60024},
  doi = {10.2196/60024},
  langid = {english},
}

@article{ref37,
  author = {Lim, S. and Schmälzle, R.},
  title = {{The effect of source disclosure on evaluation of AI-generated messages}},
  date = {2024},
  journaltitle = {Computers in Human Behavior: Artificial Humans},
  volume = {2},
  number = {1},
  pages = {100058},
  doi = {10.1016/j.chbah.2024.100058},
  langid = {english},
}

@article{ref38,
  author = {Liu, J. and Sun, Y. and Xiao, K.},
  title = {{Psychological mechanisms linking AI hallucinations to user trust and behavioral intentions toward AI-generated videos: An S–O–R perspective}},
  date = {2026},
  journaltitle = {Frontiers in Psychology},
  volume = {17},
  pages = {1781974},
  doi = {10.3389/fpsyg.2026.1781974},
  langid = {english},
}

@incollection{ref39,
  author = {Long, D. and Magerko, B.},
  title = {{What is AI literacy? Competencies and design considerations}},
  date = {2020},
  booktitle = {{Proceedings of the 2020 CHI Conference on Human Factors in Computing Systems}},
  pages = {1--16},
  doi = {10.1145/3313831.3376727},
  langid = {english},
}

@incollection{ref40,
  author = {Longoni, C. and Fradkin, A. and Cian, L. and Pennycook, G.},
  title = {{News from generative artificial intelligence is believed less}},
  date = {2022},
  booktitle = {{2022 ACM Conference on Fairness, Accountability, and Transparency}},
  pages = {97--106},
  doi = {10.1145/3531146.3533077},
  langid = {english},
}

@article{ref41,
  author = {Miller, E. J. and Steward, B. A. and Witkower, Z. and Sutherland, C. A. M. and Krumhuber, E. G. and Dawel, A.},
  title = {{AI hyperrealism: Why AI faces are perceived as more real than human ones}},
  date = {2023},
  journaltitle = {Psychological Science},
  volume = {34},
  number = {12},
  pages = {1390--1403},
  doi = {10.1177/09567976231207095},
  langid = {english},
}

@article{ref42,
  author = {Millet, K. and Buehler, F. and Du, G. and Kokkoris, M. D.},
  title = {{Defending humankind: Anthropocentric bias in the appreciation of AI art}},
  date = {2023},
  journaltitle = {Computers in Human Behavior},
  volume = {143},
  pages = {107707},
  doi = {10.1016/j.chb.2023.107707},
  langid = {english},
}

@article{ref43,
  author = {Monahan, L. and Martin, M. and Zaitsev, A. and Bartelt, V. and {Rahman Noordeen}, A.},
  title = {{Do I spy AI? The impact of AI-generated images on trust and donation behaviors}},
  date = {2025},
  journaltitle = {First Monday},
  volume = {30},
  number = {4},
  doi = {10.5210/fm.v30i4.13799},
  langid = {english},
}

@article{ref44,
  author = {Nakagawa, S. and Johnson, P. C. D. and Schielzeth, H.},
  title = {{The coefficient of determination R² and intra-class correlation coefficient from generalized linear mixed-effects models revisited and expanded}},
  date = {2017},
  journaltitle = {Journal of The Royal Society Interface},
  volume = {14},
  number = {134},
  pages = {20170213},
  doi = {10.1098/rsif.2017.0213},
  langid = {english},
}

@article{ref45,
  author = {Nightingale, S. J. and Farid, H.},
  title = {{AI-synthesized faces are indistinguishable from real faces and more trustworthy}},
  date = {2022},
  journaltitle = {Proceedings of the National Academy of Sciences},
  volume = {119},
  number = {8},
  pages = {e2120481119},
  doi = {10.1073/pnas.2120481119},
  langid = {english},
}

@article{ref46,
  author = {Orquin, J. L. and {Mueller Loose}, S.},
  title = {{Attention and choice: A review on eye movements in decision making}},
  date = {2013},
  journaltitle = {Acta Psychologica},
  volume = {144},
  number = {1},
  pages = {190--206},
  doi = {10.1016/j.actpsy.2013.06.003},
  langid = {english},
}

@article{ref47,
  author = {Park, S. and Nan, X.},
  title = {{Generative AI and misinformation: A scoping review of the role of generative AI in the generation, detection, mitigation, and impact of misinformation}},
  date = {2026},
  journaltitle = {AI \& Society},
  volume = {41},
  number = {2},
  pages = {1501--1515},
  doi = {10.1007/s00146-025-02620-3},
  langid = {english},
}

@article{ref48,
  author = {Patterson, A. S. and Nicklin, C. and Vitta, J. P.},
  title = {{Methodological recommendations for webcam-based eye tracking: A scoping review}},
  date = {2025},
  journaltitle = {Research Methods in Applied Linguistics},
  volume = {4},
  number = {3},
  pages = {100244},
  doi = {10.1016/j.rmal.2025.100244},
  langid = {english},
}

@article{ref49,
  author = {Pawelczyk, F. and Dimmery, D. and Yan, P.},
  title = {{Implied authenticity effect? The impact of explicit labels on AI-generated content}},
  date = {2026},
  journaltitle = {Proceedings of the International AAAI Conference on Web and Social Media},
  volume = {20},
  number = {1},
  pages = {1738--1766},
  doi = {10.1609/icwsm.v20i1.42721},
  langid = {english},
}

@article{ref50,
  author = {Pennycook, G. and Bear, A. and Collins, E. T. and Rand, D. G.},
  title = {{The implied truth effect: Attaching warnings to a subset of fake news headlines increases perceived accuracy of headlines without warnings}},
  date = {2020},
  journaltitle = {Management Science},
  volume = {66},
  number = {11},
  pages = {4944--4957},
  doi = {10.1287/mnsc.2019.3478},
  langid = {english},
}

@article{ref51,
  author = {Pieters, R. and Wedel, M.},
  title = {{Attention capture and transfer in advertising: Brand, pictorial, and text-size effects}},
  date = {2004},
  journaltitle = {Journal of Marketing},
  volume = {68},
  number = {2},
  pages = {36--50},
  doi = {10.1509/jmkg.68.2.36.27794},
  langid = {english},
}

@article{ref52,
  author = {Pinski, M. and Benlian, A.},
  title = {{AI literacy for users – a comprehensive review and future research directions of learning methods, components, and effects}},
  date = {2024},
  journaltitle = {Computers in Human Behavior: Artificial Humans},
  volume = {2},
  number = {1},
  pages = {100062},
  doi = {10.1016/j.chbah.2024.100062},
  langid = {english},
}

@article{ref53,
  author = {Reber, R. and Schwarz, N.},
  title = {{Effects of perceptual fluency on judgments of truth}},
  date = {1999},
  journaltitle = {Consciousness and Cognition},
  volume = {8},
  number = {3},
  pages = {338--342},
  doi = {10.1006/ccog.1999.0386},
  langid = {english},
}

@article{ref54,
  author = {Reis, M. and Reis, F. and Kunde, W.},
  title = {{Influence of believed AI involvement on the perception of digital medical advice}},
  date = {2024},
  journaltitle = {Nature Medicine},
  volume = {30},
  number = {11},
  pages = {3098--3100},
  doi = {10.1038/s41591-024-03180-7},
  langid = {english},
}

@article{ref55,
  author = {Resulbegoviq, H. and Hlebec, V. and {Pejić Bach}, M. and Stamatović, I.},
  title = {{Eye tracking and AI-generated content: A systematic literature review of visual attention, cognitive processing, and user engagement}},
  date = {2026},
  journaltitle = {Journal of Eye Movement Research},
  volume = {19},
  number = {5},
  pages = {97},
  doi = {10.3390/jemr19050097},
  langid = {english},
}

@article{ref56,
  author = {Schilke, O. and Reimann, M.},
  title = {{The transparency dilemma: How AI disclosure erodes trust}},
  date = {2025},
  journaltitle = {Organizational Behavior and Human Decision Processes},
  volume = {188},
  pages = {104405},
  doi = {10.1016/j.obhdp.2025.104405},
  langid = {english},
}

@article{ref57,
  author = {Shen, C. and Kasra, M. and Pan, W. and Bassett, G. A. and Malloch, Y. and O’Brien, J. F.},
  title = {{Fake images: The effects of source, intermediary, and digital media literacy on contextual assessment of image credibility online}},
  date = {2019},
  journaltitle = {New Media \& Society},
  volume = {21},
  number = {2},
  pages = {438--463},
  doi = {10.1177/1461444818799526},
  langid = {english},
}

@article{ref58,
  author = {Shi, Y. and Jiang, Z.},
  title = {{Consumer responses to AI disclosure labels: The role of novelty and authenticity}},
  date = {2026},
  journaltitle = {Sage Open},
  volume = {16},
  number = {1},
  pages = {21582440261417793},
  doi = {10.1177/21582440261417793},
  langid = {english},
}

@article{ref59,
  author = {Slim, M. S. and Kandel, M. and Yacovone, A. and Snedeker, J.},
  title = {{Webcams as windows to the mind? A direct comparison between in-lab and Web-based eye-tracking methods}},
  date = {2024},
  journaltitle = {Open Mind},
  volume = {8},
  pages = {1369--1424},
  doi = {10.1162/opmi_a_00171},
  langid = {english},
}

@article{ref60,
  author = {Steinfeld, N.},
  title = {{How do users examine online messages to determine if they are credible? An eye-tracking study of digital literacy, visual attention to metadata, and success in misinformation identification}},
  date = {2023},
  journaltitle = {Social Media + Society},
  volume = {9},
  number = {3},
  pages = {20563051231196871},
  doi = {10.1177/20563051231196871},
  langid = {english},
}

@article{ref61,
  author = {Suarez-Lledo, V. and Alvarez-Galvez, J.},
  title = {{Prevalence of health misinformation on social media: Systematic review}},
  date = {2021},
  journaltitle = {Journal of Medical Internet Research},
  volume = {23},
  number = {1},
  pages = {e17187},
  doi = {10.2196/17187},
  langid = {english},
}

@article{ref62,
  author = {Sun, X. and Ma, R. and Wei, S. and Cesar, P. and Bosch, J. A. and {El Ali}, A.},
  title = {{Understanding trust toward human versus AI-generated health information through behavioral and physiological sensing}},
  date = {2026},
  journaltitle = {International Journal of Human-Computer Studies},
  volume = {209},
  pages = {103714},
  doi = {10.1016/j.ijhcs.2025.103714},
  langid = {english},
}

@online{ref63,
  author = {{U.S. Department of Health and Human Services}},
  title = {{Risk Less. Do More. campaign ads}},
  date = {2024},
  url = {https://www.hhs.gov/risk-less-do-more/campaign-ads/index.html},
  langid = {english},
}

@article{ref64,
  author = {Velásquez-Salamanca, D. and Martín-Pascual and {M. Á.} and Andreu-Sánchez, C.},
  title = {{Interpretation of AI-generated vs. human-made images}},
  date = {2025},
  journaltitle = {Journal of Imaging},
  volume = {11},
  number = {7},
  pages = {227},
  doi = {10.3390/jimaging11070227},
  langid = {english},
}

@article{ref65,
  author = {Wittenberg, C. and Epstein, Z. and Berinsky, A. J. and Rand, D. G.},
  title = {{Labeling AI-generated content: Promises, perils, and future directions}},
  date = {2024},
  journaltitle = {An MIT Exploration of Generative AI},
  doi = {10.21428/e4baedd9.0319e3a6},
  langid = {english},
}

@article{ref66,
  author = {Wojdynski, B. W. and Evans, N. J.},
  title = {{Going native: Effects of disclosure position and language on the recognition and evaluation of online native advertising}},
  date = {2016},
  journaltitle = {Journal of Advertising},
  volume = {45},
  number = {2},
  pages = {157--168},
  doi = {10.1080/00913367.2015.1115380},
  langid = {english},
}

@article{ref67,
  author = {Wu, L. and Dodoo, N. A. and Wen, T. J.},
  title = {{Disclosing AI’s involvement in advertising to consumers: A task-dependent perspective}},
  date = {2025},
  journaltitle = {Journal of Advertising},
  volume = {54},
  number = {1},
  pages = {20--38},
  doi = {10.1080/00913367.2024.2309929},
  langid = {english},
}

@article{ref68,
  author = {Zhang, L. and Hur, C.},
  title = {{The impact of generative AI images on consumer attitudes in advertising}},
  date = {2025},
  journaltitle = {Administrative Sciences},
  volume = {15},
  number = {10},
  pages = {395},
  doi = {10.3390/admsci15100395},
  langid = {english},
}

@article{ref69,
  author = {Zheng, K. and Wang, Y. and Sun, Z.},
  title = {{Seeing AI in the byline: Disclosure labels, visual scrutiny, and trust in AI-attributed news}},
  date = {2026},
  journaltitle = {Journal of Applied Social Psychology},
  howpublished = {Advance online publication},
  doi = {10.1111/jasp.70084},
  langid = {english},
}
\end{document}

\raggedbottom
{\small
{\LARGE\bfseries Supporting Information\par}

{\large\bfseries Image Quality, Not Disclosure Labels, Shapes the Credibility of Artificial Intelligence–Generated Health Advertisements: Evidence From Webcam Eye Tracking\par}

Alkistis Kotsafti-Apergi, Elli Rizouli, Chrysanthi Nega and Panagiotis Kourtesis

\emph{Supplementary methods, tables and figure for the article “Image Quality, Not Disclosure Labels, Shapes the Credibility of Artificial Intelligence–Generated Health Advertisements: Evidence From Webcam Eye Tracking”. Table and figure numbers refer to the main text.}

\section*{Supplementary Methods}\pdfbookmark[1]{Supplementary Methods}{supp-0}

\subsection*{Stimulus Generation}

For each original, two AI-generated versions were created with the Nano Banana Pro image model (Google), using prompts written with ChatGPT (OpenAI). The high-quality prompt asked for a photorealistic image that preserved the theme and emotional tone of the original without copying its composition, with natural lighting, realistic anatomy and no visible AI artefacts. The low-quality prompt asked for the same theme and tone but with deliberate AI-like flaws (e.g., odd lighting, inconsistent textures, subtle asymmetry, stiff poses, oversaturated or flat colours), while keeping all elements recognisable. All advertisements were 1024 × 1024 pixels and were shown at the same size in the centre of the screen.

\subsection*{Eye Tracking and Gaze Measures}

The experiment ran in the Chrome or Edge browser on Windows 10 computers (browser viewport typically 1920 × 945 pixels). Gaze was sampled at the frame rate of the webcam (median ≈ 35 Hz), with a mean precision (standard deviation of the gaze estimates) of about 95 pixels. No fixation detection was applied. Dwell time in an AOI was computed from the raw gaze samples as the sum of the intervals between consecutive samples that fell inside the AOI, which replicates Gorilla’s own zone output. The share of trial time divided this dwell by the sum of all inter-sample intervals of the trial, the quantity over which the dwell is summed.

The AOIs were drawn separately on each picture in Gorilla (Figure S1), and the face and body AOIs differed in size across the three versions of a theme. Dwell density was therefore the share of picture-viewing time spent in the face or body AOI (AOI dwell divided by picture dwell) divided by the AOI’s share of the picture area (AOI area divided by picture area), so that 1 indicates viewing time proportional to area. AOI areas were computed per advertisement by summing the zones of each category and dividing by the picture zone. The banner, whose size was nearly constant, and the whole picture were analysed as the empirical logit of the share of trial time, ln((share + .005) / (1 − share + .005)). These scales were chosen from residual diagnostics. The residuals of the raw densities were close to symmetric (skewness 0.38 for the face and 0.41 for the body), whereas the raw banner share was skewed (skewness 1.98) and heteroscedastic (ratio of the largest to the smallest residual standard deviation across tertiles of the fitted values = 8.22); its empirical logit gave a skewness of 0.29 and a ratio of 1.89. For the whole picture, the empirical logit gave a skewness of 0.26 and a ratio of 1.09 (raw share: −1.04 and 2.67).

The high-quality version of the play advertisement had an extra child AOI, so its face and body AOIs are not comparable with those of the other play versions; the face and body models were therefore repeated without the play theme. The raw shares were also modelled with and without the log AOI area (z-scored) as a covariate (Table S1). The latency of the first gaze sample on the face (log ms), a secondary measure, did not depend on disclosure (\textit{p} = .971), fidelity (\textit{p} = .713) or their interaction (\textit{p} = .627).

\subsection*{Statistical Models and Effect Sizes}

The random-effects ladder started from by-participant random intercepts and fidelity slopes plus random intercepts for the four themes and the 12 pictures and was reduced step by step (dropping the theme intercept, then the slope correlations, then the slopes) until the model converged without a singular fit. The structure retained for every model is listed in Table S3. All continuous predictors (attitudes towards AI, AI literacy, presentation position, calibration error and the attention terms) were z-scored, which leaves the \textit{F}-tests, \textit{p} values and estimated marginal means unchanged. The semi-partial \textit{R}\textsuperscript{2} (\textit{sr}\textsuperscript{2}) of a term was the marginal \textit{R}\textsuperscript{2} of the full model minus the marginal \textit{R}\textsuperscript{2} of the same model refitted without that term \parencite{ref44}. The standardised coefficient (β) of a continuous predictor was its effect per standard deviation of the predictor divided by the standard deviation of the outcome. Marginal and conditional \textit{R}\textsuperscript{2} are reported for the primary credibility model. Holm families were, for example, the three fidelity contrasts, the eight covariate terms of the moderation model, the three simple slopes, the four AOIs for each design effect and each covariate, and the six attention terms. Residual distributions were inspected for every model.

\subsection*{Disclosure Label Analyses}

A look at the label required at least 100 ms of accumulated gaze inside the label strip, because the strip was 77 pixels high whereas the median calibration error was about 125 pixels, so a single sample inside the strip is not reliable evidence of a look. The any-sample criterion was used as a sensitivity check and gave the same conclusions (fidelity × looked \textit{p} = .059; all contrasts Holm \textit{p} ≥ .156). A visit was a run of samples inside the label lasting at least 100 ms, with gaps shorter than 100 ms merged.

Whether the label was looked at was modelled with a binomial generalised linear mixed model (GLMM) with fidelity, position and calibration error as predictors and random intercepts for participants and pictures; terms were tested with likelihood-ratio tests. A second GLMM replaced fidelity with the label text (“Human-Made” vs “AI-Generated”) and added the z-scored area of the label AOI, because the label zones were drawn at different sizes (median 0.0243 vs 0.0295 normalised screen units). Dwell per look (log ms) and the share of trial time on the label were modelled with linear mixed-effects models. Whether noticing the label changed credibility was tested in the Labels condition with a model of credibility on fidelity, looked (yes/no), their interaction, the participant’s share of advertisements with a look, and the covariates. A second model added the No Labels trials as a control and compared three exposure levels within each fidelity level (no label, label not looked at, label looked at). Finally, within-person-centred and between-person (participant mean) terms for face dwell density, the banner empirical logit and the label share of trial time, each z-scored, were added to the primary credibility model (RQ5).

\clearpage
\pdfbookmark[1]{Figure S1}{supp-S1}
\noindent\textbf{Figure S1.} \textit{Areas of Interest Defined for Each Advertisement}\par\vspace{4pt}
\begin{center}\includegraphics[height=0.80\textheight]{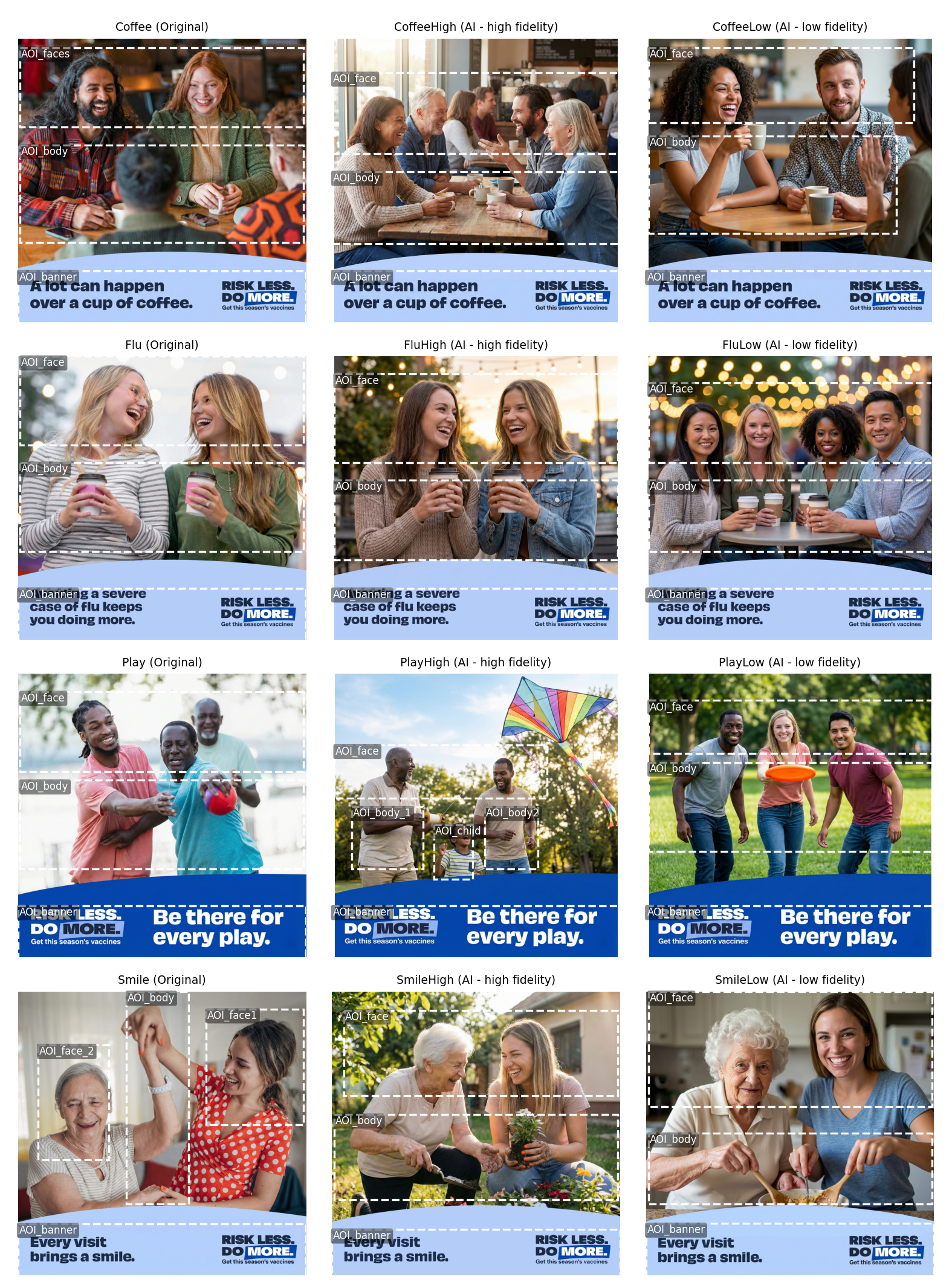}\end{center}
\par{\footnotesize\textit{Note.} Areas of interest as defined in Gorilla for each advertisement (dashed rectangles: face, body, banner; a child AOI in PlayHigh). In the Labels condition an additional AOI covered the disclosure label shown above the picture (not drawable on the picture itself). Rows are the four themes; columns are the original photograph and the high-quality and low-quality AI-generated versions. Because the AOIs were drawn separately on each picture, their size differs across the versions of a theme, so face and body attention was analysed as dwell density.\par}
\clearpage

\pdfbookmark[1]{Table S1}{supp-S1}
\Needspace{8\baselineskip}
\noindent\textbf{Table S1.} \textit{Sensitivity Analyses of the Gaze Models: Raw Shares of Trial Time, Dwell Density Without the Play Theme, and Raw Shares With AOI Area as a Covariate}\par\nopagebreak\vspace{2pt}
{\footnotesize\setlength{\tabcolsep}{4pt}\renewcommand{\arraystretch}{1.15}
\begin{longtable}{L{0.46667\dimexpr\textwidth-40pt\relax}L{0.11111\dimexpr\textwidth-40pt\relax}L{0.20000\dimexpr\textwidth-40pt\relax}L{0.13333\dimexpr\textwidth-40pt\relax}L{0.08889\dimexpr\textwidth-40pt\relax}}
\toprule
Effect & \textit{F} & \textit{df} & \textit{p} & \textit{sr}\textsuperscript{2} \\
\midrule\endfirsthead
\multicolumn{5}{@{}l}{\textbf{Table S1.} Continued}\\[3pt]\toprule
Effect & \textit{F} & \textit{df} & \textit{p} & \textit{sr}\textsuperscript{2} \\
\midrule\endhead
\midrule\multicolumn{5}{r}{\footnotesize Continued on next page}\\\endfoot
\bottomrule\endlastfoot
\multicolumn{5}{@{}l}{\textit{Face: raw share of trial time}} \\
Disclosure condition & 0.43 & 1, 151.4 & .514 & .001 \\
Image fidelity & 0.20 & 2, 9.0 & .821 & .003 \\
Presentation position & 41.82 & 1, 1604.0 & < .001 & .020 \\
Calibration error & 14.25 & 1, 1457.6 & < .001 & .011 \\
Disclosure × Fidelity & 0.27 & 2, 1647.5 & .760 & .000 \\
\multicolumn{5}{@{}l}{\textit{Body: raw share of trial time}} \\
Disclosure condition & 0.11 & 1, 150.8 & .739 & .000 \\
Image fidelity & 0.56 & 2, 9.0 & .592 & .019 \\
Presentation position & 12.18 & 1, 1654.4 & < .001 & .006 \\
Calibration error & 1.67 & 1, 1253.9 & .196 & .001 \\
Disclosure × Fidelity & 1.43 & 2, 1647.1 & .240 & .001 \\
\multicolumn{5}{@{}l}{\textit{Text banner: raw share of trial time}} \\
Disclosure condition & 0.00 & 1, 151.7 & .974 & .000 \\
Image fidelity & 0.01 & 2, 9.0 & .989 & .000 \\
Presentation position & 5.67 & 1, 89.3 & .019 & .002 \\
Calibration error & 0.14 & 1, 1558.6 & .713 & .000 \\
Disclosure × Fidelity & 0.74 & 2, 1648.6 & .476 & .001 \\
\multicolumn{5}{@{}l}{\textit{Whole picture: raw share of trial time}} \\
Disclosure condition & 1.24 & 1, 148.4 & .267 & .005 \\
Image fidelity & 0.23 & 2, 8.6 & .798 & .000 \\
Presentation position & 0.04 & 1, 282.2 & .846 & .000 \\
Calibration error & 44.13 & 1, 1571.6 & < .001 & .034 \\
Disclosure × Fidelity & 0.62 & 2, 1644.0 & .539 & .000 \\
\multicolumn{5}{@{}l}{\textit{Face: dwell density without the play theme}} \\
Disclosure condition & 0.01 & 1, 151.4 & .942 & .000 \\
Image fidelity & 0.49 & 2, 6.0 & .636 & .003 \\
Presentation position & 35.26 & 1, 708.1 & < .001 & .025 \\
Calibration error & 2.81 & 1, 1080.9 & .094 & .003 \\
Disclosure × Fidelity & 0.39 & 2, 1199.1 & .677 & .000 \\
\multicolumn{5}{@{}l}{\textit{Body: dwell density without the play theme}} \\
Disclosure condition & 0.00 & 1, 150.7 & .973 & .000 \\
Image fidelity & 0.49 & 2, 5.8 & .637 & .001 \\
Presentation position & 21.65 & 1, 206.8 & < .001 & .017 \\
Calibration error & 0.59 & 1, 827.8 & .442 & .001 \\
Disclosure × Fidelity & 1.73 & 2, 1199.0 & .177 & .002 \\
\multicolumn{5}{@{}l}{\textit{Face: raw share with log AOI area (z) as a covariate}} \\
Disclosure condition & 0.42 & 1, 151.4 & .518 & .001 \\
Image fidelity & 1.09 & 2, 7.9 & .382 & .008 \\
Log AOI area (z) & 12.30 & 1, 8.7 & .007 & .052 \\
Presentation position & 43.72 & 1, 1251.0 & < .001 & .024 \\
Calibration error & 14.31 & 1, 1456.6 & < .001 & .011 \\
Disclosure × Fidelity & 0.29 & 2, 1647.4 & .750 & .000 \\
\multicolumn{5}{@{}l}{\textit{Body: raw share with log AOI area (z) as a covariate}} \\
Disclosure condition & 0.11 & 1, 150.8 & .744 & .000 \\
Image fidelity & 0.05 & 2, 8.0 & .956 & .000 \\
Log AOI area (z) & 58.92 & 1, 8.2 & < .001 & .135 \\
Presentation position & 14.06 & 1, 805.3 & < .001 & .008 \\
Calibration error & 1.64 & 1, 1256.3 & .201 & .001 \\
Disclosure × Fidelity & 1.38 & 2, 1647.4 & .252 & .001 \\
\end{longtable}}
\par{\footnotesize\textit{Note.} Same random structures and covariates as the primary gaze models (Table 5), except where Table S3 shows otherwise. Raw share = share of trial time (dwell divided by the sum of inter-sample intervals). The play theme was excluded in two models because its high-quality version had an extra child AOI. Log AOI area = log of the AOI’s share of the picture area, z-scored. \textit{sr}\textsuperscript{2} = semi-partial \textit{R}\textsuperscript{2}. Fidelity, disclosure and their interaction were not significant in any specification, whereas AOI area predicted the raw face and body shares.\par}
\medskip

\pdfbookmark[1]{Table S2}{supp-S2}
\Needspace{8\baselineskip}
\noindent\textbf{Table S2.} \textit{Robustness Check: 2 × 3 Mixed ANOVA and ANCOVA (With AIAS-4) on Participants’ Cell Means of Message Credibility (Greenhouse–Geisser Corrected)}\par\nopagebreak\vspace{2pt}
{\footnotesize\setlength{\tabcolsep}{4pt}\renewcommand{\arraystretch}{1.15}
\begin{longtable}{L{0.58333\dimexpr\textwidth-40pt\relax}L{0.12500\dimexpr\textwidth-40pt\relax}L{0.15278\dimexpr\textwidth-40pt\relax}L{0.08333\dimexpr\textwidth-40pt\relax}L{0.05556\dimexpr\textwidth-40pt\relax}}
\toprule
Effect & \textit{F} & \textit{df} & \textit{p} & η\textsubscript{p}\textsuperscript{2} \\
\midrule\endfirsthead
\multicolumn{5}{@{}l}{\textbf{Table S2.} Continued}\\[3pt]\toprule
Effect & \textit{F} & \textit{df} & \textit{p} & η\textsubscript{p}\textsuperscript{2} \\
\midrule\endhead
\midrule\multicolumn{5}{r}{\footnotesize Continued on next page}\\\endfoot
\bottomrule\endlastfoot
\multicolumn{5}{@{}l}{\textit{Mixed ANOVA}} \\
Disclosure condition & 0.25 & 1.00, 153.0 & .620 & .002 \\
Image fidelity & 154.83 & 1.90, 290.2 & < .001 & .503 \\
Disclosure × Fidelity & 6.97 & 1.90, 290.2 & .001 & .044 \\
\multicolumn{5}{@{}l}{\textit{Mixed ANCOVA (AIAS)}} \\
Disclosure condition & 0.15 & 1.00, 152.0 & .700 & .001 \\
AIAS-4 & 4.49 & 1.00, 152.0 & .036 & .029 \\
Image fidelity & 160.29 & 1.89, 287.8 & < .001 & .513 \\
Disclosure × Fidelity & 7.75 & 1.89, 287.8 & < .001 & .049 \\
AIAS-4 × Fidelity & 6.60 & 1.89, 287.8 & .002 & .042 \\
\multicolumn{5}{@{}l}{\textit{Holm-corrected pairwise fidelity contrasts on the cell means}} \\
Original − AI-high (difference = 0.27) & \textit{t} = 4.05 & 153 & < .001 & — \\
Original − AI-low (difference = 1.15) & \textit{t} = 15.18 & 153 & < .001 & — \\
AI-high − AI-low (difference = 0.89) & \textit{t} = 14.09 & 153 & < .001 & — \\
\end{longtable}}
\par{\footnotesize\textit{Note.} afex::aov\_car (Greenhouse–Geisser corrected); the omnibus conclusions match the mixed models (Table 3). Pairwise contrasts: Holm-corrected comparisons of the participants’ cell means, which treat the 12 pictures as fixed. The mixed model tests the same differences against the variability between pictures (Table 4), where originals and high-quality AI images did not differ reliably.\par}
\medskip

\pdfbookmark[1]{Table S3}{supp-S3}
\Needspace{8\baselineskip}
\noindent\textbf{Table S3.} \textit{Random-Effects Structures Retained for Each Mixed Model (First Structure of the Pre-Specified Ladder That Converged Without a Singular Fit) and the Fixed Effects of Each Model}\par\nopagebreak\vspace{2pt}
{\footnotesize\setlength{\tabcolsep}{4pt}\renewcommand{\arraystretch}{1.15}
\begin{longtable}{L{0.24545\dimexpr\textwidth-16pt\relax}L{0.75455\dimexpr\textwidth-16pt\relax}}
\toprule
Model & Formula (lme4 syntax) \\
\midrule\endfirsthead
\multicolumn{2}{@{}l}{\textbf{Table S3.} Continued}\\[3pt]\toprule
Model & Formula (lme4 syntax) \\
\midrule\endhead
\midrule\multicolumn{2}{r}{\footnotesize Continued on next page}\\\endfoot
\bottomrule\endlastfoot
credibility (primary) & credibility\_mean \textasciitilde{} label * fidelity + aias\_z + literacy\_z + position\_z + (1 + fidelity | pid) + (1 | theme) + (1 | stimulus) \\
credibility (moderation) & credibility\_mean \textasciitilde{} label * fidelity * (aias\_z + literacy\_z) + position\_z + (1 | pid) + (1 | theme) + (1 | stimulus) \\
gaze: face (dwell density) & face\_density \textasciitilde{} label * fidelity + position\_z + calerr\_z + (1 | pid) + (1 | theme) + (1 | stimulus) \\
gaze: body (dwell density) & body\_density \textasciitilde{} label * fidelity + position\_z + calerr\_z + (1 | pid) + (1 | stimulus) \\
gaze: banner (empirical logit) & banner\_el \textasciitilde{} label * fidelity + position\_z + calerr\_z + (1 | pid) + (1 | stimulus) \\
gaze: whole picture (empirical logit) & image\_el \textasciitilde{} label * fidelity + position\_z + calerr\_z + (1 | pid) + (1 | stimulus) \\
gaze sensitivity: raw shares (four AOIs) & <aoi>\_prop \textasciitilde{} label * fidelity + position\_z + calerr\_z + (1 | pid) + (1 | stimulus) \\
gaze sensitivity: density without play (face, body) & <aoi>\_density \textasciitilde{} label * fidelity + position\_z + calerr\_z + (1 | pid) + (1 | stimulus) \\
gaze sensitivity: raw share + AOI area (face, body) & <aoi>\_prop \textasciitilde{} label * fidelity + log\_area\_z + position\_z + calerr\_z + (1 | pid) + (1 | stimulus) \\
attitudes and literacy -> gaze (RQ1, RQ2) & each primary gaze model + aias\_z + literacy\_z (same random structure) \\
label looked (GLMM) & looked \textasciitilde{} fidelity + position\_c + calerr\_c + (1 | pid) + (1 | stimulus) \\
label looked by label text (GLMM) & looked \textasciitilde{} label\_shown + label\_area\_z + position\_z + calerr\_z + (1 | pid) + (1 | stimulus) \\
label dwell & log\_dwell \textasciitilde{} fidelity + position\_c + calerr\_c + (1 | pid) + (1 | stimulus) \\
label share & label\_prop \textasciitilde{} fidelity + position\_c + calerr\_c + (1 | pid) + (1 | stimulus) \\
credibility | looked & credibility\_mean \textasciitilde{} fidelity * looked + look\_share\_bm + aias\_c + literacy\_c + position\_c + (1 + fidelity | pid) + (1 | theme) + (1 | stimulus) \\
credibility | exposure & credibility\_mean \textasciitilde{} fidelity * exposure + aias\_c + literacy\_c + position\_c + (1 + fidelity | pid) + (1 | stimulus) \\
attention -> credibility (RQ5) & credibility\_mean \textasciitilde{} label * fidelity + aias\_z + literacy\_z + position\_z + face\_att\_wc + face\_att\_bm + banner\_att\_wc + banner\_att\_bm + label\_att\_wc + label\_att\_bm + (1 + fidelity | pid) + (1 | theme) + (1 | stimulus) \\
\end{longtable}}
\par{\footnotesize\textit{Note.} Ladder: (1 + fidelity | participant) + (1 | theme) + (1 | stimulus) → drop theme → uncorrelated slopes → intercepts only. pid = participant. \_z = z-scored; \_c = centred (z-scoring would leave the tests of these models unchanged); \_wc = within-person-centred; \_bm = between-person (participant) mean; <aoi> = face, body, banner or picture.\par}
\medskip

\pdfbookmark[1]{Table S4}{supp-S4}
\Needspace{8\baselineskip}
\noindent\textbf{Table S4.} \textit{Message Credibility by Ad Picture (All Participants)}\par\nopagebreak\vspace{2pt}
{\footnotesize\setlength{\tabcolsep}{4pt}\renewcommand{\arraystretch}{1.15}
\begin{longtable}{L{0.23256\dimexpr\textwidth-48pt\relax}L{0.18605\dimexpr\textwidth-48pt\relax}L{0.32558\dimexpr\textwidth-48pt\relax}L{0.09302\dimexpr\textwidth-48pt\relax}L{0.09302\dimexpr\textwidth-48pt\relax}L{0.06977\dimexpr\textwidth-48pt\relax}}
\toprule
Theme & Fidelity & Picture file & \textit{M} & \textit{SD} & \textit{n} \\
\midrule\endfirsthead
\multicolumn{6}{@{}l}{\textbf{Table S4.} Continued}\\[3pt]\toprule
Theme & Fidelity & Picture file & \textit{M} & \textit{SD} & \textit{n} \\
\midrule\endhead
\midrule\multicolumn{6}{r}{\footnotesize Continued on next page}\\\endfoot
\bottomrule\endlastfoot
coffee & Original & Coffee.png & 4.75 & 1.37 & 155 \\
coffee & AI-high & CoffeeHigh.png & 4.58 & 1.37 & 155 \\
coffee & AI-low & CoffeeLow.png & 4.01 & 1.50 & 155 \\
flu & Original & Flu.png & 4.44 & 1.41 & 155 \\
flu & AI-high & FluHigh.png & 4.14 & 1.38 & 155 \\
flu & AI-low & FluLow.png & 3.51 & 1.45 & 155 \\
play & Original & Play.png & 5.22 & 1.33 & 155 \\
play & AI-high & PlayHigh.png & 4.97 & 1.41 & 155 \\
play & AI-low & PlayLow.png & 3.79 & 1.47 & 155 \\
smile & Original & Smile.png & 5.43 & 1.21 & 155 \\
smile & AI-high & SmileHigh.png & 5.03 & 1.35 & 155 \\
smile & AI-low & SmileLow.png & 3.86 & 1.48 & 155 \\
\end{longtable}}
\par{\footnotesize\textit{Note.} Trial-level means per picture; the between-picture variance is the denominator of the fidelity test in the mixed model.\par}
\medskip

\printbibliography[title={References}]
}